\pdfoutput=1
\documentclass[11pt,a4paper]{article}
\usepackage[margin=23mm,headheight=15pt]{geometry}
\usepackage{amsmath,amssymb,amsthm,graphicx,xcolor,fancyhdr,booktabs}
\usepackage{mleftright}\mleftright
\usepackage[tableposition=top,font=small,labelfont=bf]{caption}
\definecolor{sea}{HTML}{006862}
\usepackage[colorlinks,linkcolor=sea,citecolor=sea,urlcolor=sea]{hyperref}
\newcommand{\e}{\varepsilon}
\newcommand{\R}{\mathbb R}
\newcommand{\doi}[1]{\href{https://doi.org/#1}{doi:#1}}
\newcommand{\W}{\mathcal W}
\newcommand{\Wr}{\operatorname{Wr}}
\newcommand{\arx}[1]{\href{https://arxiv.org/abs/#1}{arXiv:#1}}
\newtheorem{theorem}{Theorem}[section]
\newtheorem{proposition}[theorem]{Proposition}
\newtheorem{corollary}[theorem]{Corollary}
\newcommand{\vect}[1]{\boldsymbol{#1}}
\newcommand{\mat}[1]{\mathsf{#1}}
\newcommand{\form}[1]{\mathfrak{#1}}
\newcommand{\dif}{\mathrm{d}}
\title{\bfseries Holonomy crossings and symplectic area\\ in classical $SU(3)$ Yang--Mills dynamics}
\author{Danail Brezov\\[3pt]
\small Department of Mathematics, UACEG, Sofia, Bulgaria\\
\small\texttt{brezov\_fte@uacg.bg}}
\date{}
\hypersetup{pdftitle={Holonomy crossings and symplectic area in classical SU(3) Yang-Mills dynamics},pdfauthor={Danail Brezov}}
\begin{document}
\setlength{\abovedisplayskip}{7pt plus 2pt minus 3pt}
\setlength{\belowdisplayskip}{7pt plus 2pt minus 3pt}
\setlength{\abovedisplayshortskip}{2pt plus 2pt}
\setlength{\belowdisplayshortskip}{4pt plus 2pt}

\maketitle
\begin{abstract}
When eigenvalues of flat holonomies approach one another, two transverse colour modes of classical $SU(3)$ Yang--Mills dynamics can interact directly while their backreaction accelerates the diagonal field. In an exact spatially homogeneous sector we separate the two effects by comparing each oscillator with a linear companion driven by the same recorded diagonal gap. The difference of the two exit determinants is then exactly twice a difference of signed symplectic areas. We identify the second-order splitting coefficient on shrinking windows and show that it can vanish away from the exchange and reflection symmetries. On short fixed physical intervals, bounded separation in scaled time allows us to recover the leading splitting from the signed spacing, the slopes and the oscillator states at the two zeros. For fixed entrance vectors with positive, unequal actions, the zeros separate. On sufficiently short intervals depending on these vectors, the splitting divided by $\eta^4\log^2\left(\frac{1}{\eta}\right)$ has positive $\limsup$ and negative $\liminf$ as $\eta\downarrow0$. For prescribed linear gaps we compute the complete quadratic polynomial in the logarithm of the separation. Finally, two gauge-invariant magnetic histories recover both signed responses for known coupling and prescribed diagonal initial data when both modes are excited.
\end{abstract}

\section{Introduction}
The spectrum of a flat connection detects a closing gap as two joint eigenvalue triples approach one another. A natural question is whether this static information can also predict what happens when a solution passes through such a configuration. On the three-torus the question can be posed cleanly: the spatial metric stays fixed, while the dimension of twisted harmonic one-forms jumps from six at a generic flat connection to twelve at a double collision and twenty-four at a central one. Only the coefficient system of the differential complex changes, not the underlying geometry.

For a single linear oscillator on an affine passage, the minimum gap and crossing speed determine the asymptotic mean action gain at fixed coupling under a uniform incoming phase distribution, a mechanism familiar from preheating and adiabatic amplification. At a triple collision the situation is richer. Two excited modes may interact even when their linear frequencies coincide throughout the reference passage, and their backreaction accelerates the diagonal field at the same time. A comparison with an uncoupled straight path would mix these two effects. We therefore record the actual diagonal history and evolve two auxiliary linear equations (companions) along it.
In an exact invariant sector in temporal gauge, Theorem~\ref{thm} shows that the two modes have a common first-order signed response, measured by the exit Wronskian between each oscillator and its companion. We use a determinant because it retains orientation, is invariant under a common area-preserving change of coordinates and weights the sine of the oriented phase difference by the product of the two endpoint norms. The agreement of the determinants does not mean that the two angular shifts are equal.

Is this first-order agreement the trace of an exact symmetry? Theorem~\ref{second} identifies the first term that distinguishes the modes, and Theorem~\ref{sharp} shows that it survives for even and odd Weber inputs but also vanishes on sets beyond the obvious symmetry lines. At a zero of the second-order coefficient the splitting is smaller than order $\eta^2$. At a simple zero on a fixed window we can go further and adjust an amplitude or an angle to keep the two determinants exactly equal for small positive coupling.
The analysis involves two time scales. In the scaled time $s=\frac{t}{\eta}$ on $|s|\le S$, comparison with a prescribed Weber equation requires control of the accumulated phase. Proposition~\ref{area} avoids this through an exact signed-area identity, which Theorem~\ref{physical} uses on short fixed physical intervals $|t|\le T$, with $T$ independent of $\eta$. On this scale Theorem~\ref{separation} shows that unequal incoming actions move the two zeros apart, so a simultaneous collision of the reference path need not survive the feedback. Two regimes follow. If the zeros stay a bounded distance apart, Theorem~\ref{nearby} reduces the leading splitting to two linear equations matched at the zeros. For fixed positive, unequal incoming actions, Theorem~\ref{fourlaw} gives the leading coefficient as a sum of contributions from both sides of each crossing. Theorem~\ref{signsix} shows that the normalized splitting takes both signs along sequences tending to zero, provided $T$ is sufficiently small for the chosen entrance vectors. The error bound in the normalized four-interval formula decays only logarithmically. For prescribed straight gaps, Theorem~\ref{finitepartlaw} computes the next two terms from the oscillatory cores and the endpoints. We also give the formula for general Weber inputs on asymmetric windows scaled with the separation. The corresponding correction for accelerating gaps remains open.
\subsection*{Relation to earlier work}
Sikora's description of abelian character varieties provides the algebraic setting for commuting triples \cite{sikora}, and shifted lattice spectra and heat kernels for flat bundles on tori are developed by Lin, Wan and Zhang \cite{lin}. Since the exterior factor on the torus is parallel, the one-form calculation reduces to three copies of the calculation for adjoint-valued functions, and the multiplicities below follow directly from the adjoint weights.

The reduction to spatially constant Yang--Mills fields goes back to the nonlinear colour oscillations of Matinyan, Savvidy and Ter-Arutyunyan-Savvidy \cite{mst}. Quartic oscillator channels of this kind were studied semiclassically by Matinyan and M\"uller \cite{mm}, and Pavel gave an unconstrained Hamiltonian formulation of the $SU(3)$ problem \cite{pavel}. Here we keep the Gauss constraint explicit and work in a two-root sector in which no gauge elimination is needed.

Parabolic scattering coefficients and the dependence on phase between successive passages are well known from preheating theory \cite{kls}, and Kofman and collaborators related light modes at enhanced symmetry points to forces on moduli \cite{trap}. Dodonov and Dodonov analysed classical and quantum amplification when an oscillator frequency passes through zero \cite{dod}. The one-mode transfer law shares an exponential factor with the Landau--Zener formula \cite{zener}, and we recall it in Section~\ref{single} only to fix conventions. These works cover the single-oscillator mechanism. Our question is different: we ask for the relative response of two classical modes once their common dynamical background has been accounted for. The force bound of Section~\ref{regular} is a gauge-theoretic counterpart of the averaged force $-J\nabla\omega$ that a fast transverse oscillation exerts on the slow motion of a strongly constrained Hamiltonian system \cite{rubin,takens,bornemann}; we prove it as a convex inclusion, without assuming adiabatic invariance of the transverse actions. The distinction between convergence of a slow path and convergence of its velocity is familiar from the same theory. The geodesic approximation for gauge fields goes back to Manton \cite{manton}, and geodesic limits on moduli of flat connections have been studied in other settings \cite{janner,popov,seraj}. We work on a fixed spatial torus and use a regular gauge chart only in Section~\ref{regular}.

The area interpretation rests on the commutator term of the Magnus expansion \cite{magnus}. What is special here is that the two interaction curves sweep oriented area about the origin at the same instantaneous rate. The difference of their chord determinants therefore measures exactly the difference of the areas swept relative to the starting points.

The paper is organized as follows. Sections~2 and~3 describe the singular strata of flat triples, reconstruct the gaps from Wilson traces and relate the heat trace to the gap geometry. Section~\ref{regular} proves a conditional acceleration bound away from the zeros of the gaps, and Section~\ref{single} resolves a single closing gap. Sections~\ref{triple}--\ref{long} contain the two-mode analysis: the invariant sector and the common response, the second-order splitting and its cancellations, and the area identity with its consequences on fixed physical intervals. Section~\ref{magsection} contrasts what the flat spectrum determines with what two magnetic histories recover, Section~\ref{finitepart} computes the finite-separation corrections, and Section~\ref{num} reports the numerical tests. The regular and crossing estimates concern different classes of solutions; in particular we do not assume that solutions controlled by the former pass through a singular point.

\paragraph{Conventions and scope.}
The regular force estimate assumes a uniform moving Coulomb slice. The crossing theorems use an exact homogeneous sector with prescribed diagonal data; those of Section~\ref{long} also require a small physical half-duration. We write $\langle x\rangle=(1+x^2)^{\frac{1}{2}}$ and $X\lesssim Y$ for $|X|\le K Y$ with a constant uniform in the indicated limit, and record additional dependence by subscripts. Scalars are italic. Bold symbols mark vector data, sans serif letters such as $\mat F_C,\mat G_C$ denote matrices and $\form A,\form V,\form F$ denote the connection, velocity one-form and curvature. The exterior differential is $\dif$ and $\mathcal Q$ denotes an ordered area functional. Notation used only in particular sections is listed in Table~\ref{tab:notation}.
\begin{table}[htbp]\centering\small
\caption{Notation that is local to individual sections.}\label{tab:notation}
\begin{tabular}{@{}lp{.72\linewidth}@{}}
\toprule
Sections & Local notation and units\\ \midrule
2--4 & $\vect{q}_a$ labels a colour row. The second index of $q_{aj}$ labels space. Section 4 uses $-2\operatorname{tr}$ for unit root norm.\\
5 & $b$ is the impact parameter and $\eta_v$ weights the single-mode feedback.\\
6--9 & $A,B$ are signed diagonal differences. From Section 6 the matrix norm uses $-\operatorname{tr}$.\\
7, Appendix A & $B_S$ is the splitting coefficient on the scaled interval $[-S,S]$.\\
8--9 & $T=\eta S$ is the physical half-duration, $\mat{G}_C^\pm$ are energy matrices and $\mathcal M_j$ are magnetic observations.\\
10 & $\ell=\log d$ for prescribed separation $d$, $\rho=d^{\frac{1}{3}}$ in the matching argument.\\

\bottomrule
\end{tabular}
\end{table}
\section{Flat triples and singular strata}
We begin by recording how the twisted cohomology of a flat connection changes at a collision of holonomy eigenvalues. Let $T^3=(\R/2\pi\mathbb Z)^3$ carry its Euclidean metric, and work on the trivial $SU(3)$ bundle. Commuting unitary matrices diagonalize simultaneously, so the space of flat holonomies modulo conjugation is $(T^2)^3/S_3$, where each $T^2$ is the diagonal maximal torus and a single permutation acts on all three factors. In diagonal gauge we write
\[
 {\form{A}}_j=i\operatorname{diag}(q_{1j},q_{2j},q_{3j}),\qquad \sum\limits_a {\vect{q}}_a=0 .
\]
The rows are the joint eigenphases around the three cycles, defined modulo integer shifts that preserve the sum. Reversing the transport convention sends ${\vect{q}}_a$ to $-{\vect{q}}_a$ and ${\vect{n}}$ to $-{\vect{n}}$ below, so it leaves all gap lengths unchanged.
For a Fourier index ${\vect{n}}\in\mathbb Z^3$ we use the convention $\exp(i {\vect{n}}\cdot\vect{x})$. The matrix unit $E_{ab}$ satisfies $[{\form{A}}_j,E_{ab}]=i(q_{aj}-q_{bj})E_{ab}$, so with ${\vect{\alpha}}_{ab}={\vect{q}}_a-{\vect{q}}_b$ the covariant differential acts on this complex line by the Fourier multiplier $i({\vect{n}}+{\vect{\alpha}}_{ab})\wedge$. When ${\vect{k}}={\vect{n}}+{\vect{\alpha}}_{ab}\ne0$, the anticommutator with contraction by $\frac{{\vect{k}}^\sharp}{i|{\vect{k}}|^2}$ is the identity, so the line carries no cohomology. A parallel complex line therefore exists exactly when ${\vect{\alpha}}_{ab}$ is integral. Conjugate roots together supply two real generators, and the two diagonal generators always survive. For $m$ coincident unordered pairs we obtain, as listed in Table~\ref{tab:cohom},
\[
 \dim_{\mathbb R} H_{\form{A}}^p=\binom{3}{p}(2+2m).
\]
\begin{table}[htbp]\centering
\caption{Collision types of a flat $SU(3)$ triple, their centralizers and the real dimensions of the twisted cohomology.}\label{tab:cohom}
\begin{tabular}{l|c|c|c|c}
Joint spectrum & $m$ & Centralizer & $\dim H_{\form{A}}^1$ & $\dim H_{\form{A}}^2$\\ \hline
Distinct &0&$T^2$&6&6\\
One pair &1&$S(U(2)\times U(1))$&12&12\\
Central &3&$SU(3)$&24&24
\end{tabular}
\end{table}
A repeated eigenvalue along a single spatial cycle is not enough; the coincidence must be joint. Near a simple double collision, logarithmic coordinates split into the common displacement of the pair, which the transposition fixes, and their difference, which it negates. The local real model is therefore
$\mathbb R^3\times(\mathbb R^3/\{\pm1\})$, with transverse link $\mathbb{RP}^2$. At each of the $3^3$ central triples the local model is $(\mathbb R^3\otimes V)/S_3$, where $V$ is the sum-zero plane of the permutation representation. Because the pair differences satisfy $\vect{\alpha}_{13}=\vect{\alpha}_{12}+\vect{\alpha}_{23}$, this is not a product of three copies of the double-collision model.

Throughout, the flat spatial metric is fixed and only the coefficient system of the differential complex changes. The additional harmonic directions appear at the linear level, before the nonlinear flatness equations and the stabilizer quotient are taken into account.

\section{Wilson traces and the twisted spectrum}\label{sec:heat}
\subsection*{Which traces determine a gap?}
The gaps that control the dynamics later are lengths of shifted lattice vectors. We first ask which gauge-invariant data determine them. Let $U_j$ denote the commuting holonomies and $z_{aj}=\exp(2\pi i q_{aj})$ their jointly ordered eigenvalues. The smallest charged spatial frequency, allowing zero, is
\[
 d(q)=\min_{a<b} d_{ab},\qquad
 d_{ab}^2=\frac{1}{4\pi^2}\sum\limits_{j=1}^3
 \arccos^2\!\big(\operatorname{Re}(z_{aj}\overline{z_{bj}})\big)
\]
since $\arccos(\cos 2\pi x)=2\pi\operatorname{dist}(x,\mathbb Z)$. By the vector triple product, the transverse operator $*\dif_{\form{A}}$ acts on a root line as $i\vect{k}\times$, with eigenvalues $\pm|{\vect{k}}|$ for ${\vect{k}}\ne0$. For $SU(2)$, writing the two eigenvalues as $\exp(\pm i\pi u_j)$, the fundamental traces $w_j$ alone suffice:
\[
 \operatorname{dist}(u,\mathbb Z^3)^2
   =\pi^{-2}\sum\limits_j\arccos^2\left(\frac{|w_j|}{2}\right).
\]
For three colours this fails, because one must also know how the eigenvalues are matched across the cycles.

\begin{proposition}\label{wilson}
For a commuting $SU(3)$ triple the 27 complex numbers
$\operatorname{tr}(U_1^{l_1}U_2^{l_2}U_3^{l_3})$, $0\le l_j\le2$, determine the joint eigencharacters with multiplicities and hence the three gaps up to simultaneous relabelling. The three individual fundamental traces need not determine even $d(q)$.
\end{proposition}
\begin{proof}
With $w=\operatorname{tr}U_j$, unitarity and determinant one give the characteristic polynomial $x^3-wx^2+\bar w x-1$. For each distinct root $z$ let
\[
 P_{j,z}=\prod\limits_{\lambda\in\operatorname{spec}(U_j)\setminus\{z\}}
 \frac{U_j-\lambda\,1}{z-\lambda}.
\]
Since the product runs over distinct roots only, this is the orthogonal spectral projector even when eigenvalues repeat. The trace of $P_{1,z_1}P_{2,z_2}P_{3,z_3}$ counts the joint multiplicity, and its expansion involves only the listed traces.

To see that individual traces do not suffice, take $D=\operatorname{diag}(z,z,z^{-2})$ and $D'=\operatorname{diag}(z,z^{-2},z)$ with $z=e^{\frac{2\pi i}{9}}$. The triples $(D,D,1)$ and $(D,D',1)$ have the same individual traces, but their gaps are zero and $\frac{1}{3}$ respectively, because in the second triple the coincident eigenvalues sit in different rows for different cycles.
\end{proof}
We do not claim Proposition~\ref{wilson} as new. Its first assertion is an explicit form of two classical facts: a unitary representation of $\mathbb Z^3$ is determined by its character, and for arbitrary tuples of matrices the conjugation invariants are generated by traces of words \cite{procesi}. The bound $l_j\le2$ on the exponents comes from the Cayley--Hamilton theorem. We include the short proof because we need the explicit projectors, and because the second assertion shows which data are actually required. The reconstruction uses redundant data, and near coincident eigenvalues the projector formula can amplify numerical errors. We use it only as an exact identifiability statement. In 102 noiseless tests, consisting of the two examples above and 100 triples with phases on a grid of denominator 97, grouping roots within $10^{-4}$ recovered the minimum gap to within $2.3\cdot10^{-15}$.

\subsection*{Heat trace for a frozen flat connection}
A spectral invariant that sees the collision without any choice of labels is the heat trace. We use the full twisted Hodge Laplacian on one-forms, which avoids the change of rank of the divergence constraint at zero frequency. Put
$\Theta_\tau(\vect{u})=\sum\limits_{\vect{n}\in\mathbb Z^3}\exp(-\tau|\vect{n}+\vect{u}|^2)$. Counting three spatial components per generator in the complexified adjoint representation gives
\[
 K_q(\tau)=\operatorname{Tr}e^{-\tau\Delta_{{\form{A}},1}}
 =6\Theta_\tau(0)+6\sum\limits_{a<b}\Theta_\tau({\vect{\alpha}}_{ab}).
\]
The conjugate roots give the same sum after $\vect n\mapsto-\vect n$. Poisson summation of the periodized Gaussian gives the dual form
\[
 K_q(\tau)=3\left(\frac{\pi}{\tau}\right)^{\frac{3}{2}}\!
 \sum\limits_{\vect{\ell}\in\mathbb Z^3}e^{-\frac{\pi^2|\vect{\ell}|^2}{\tau}}
 \left(\left|\sum\limits_a e^{2\pi i\vect{\ell}\cdot {\vect{q}}_a}\right|^2-1\right).
\]
The bracket is the adjoint character of the winding holonomy. All algebraic short-time coefficients therefore coincide for these connections, and the holonomy enters only through exponentially small winding terms. At long times the trace tends to $6$, $12$ or $24$ according to the joint collision type.

\subsection*{Resolving a near collision}
Near a double collision let $\vect{\delta}$ be the small difference of the colliding rows modulo integers, and keep the other two differences bounded away from the lattice. If $|\vect{\delta}|<\frac{1}{4}$, every other translate of this difference has length at least $\frac{3}{4}$, so uniformly for $\tau\ge1$
\[
 K_q(\tau)=6+6e^{-\tau|\vect{\delta}|^2}+O(e^{-c\tau}).
\]
Indeed, all omitted lengths are bounded below uniformly, and the remaining Gaussian sum at half the time is uniformly bounded on a compact period cell. At a central triple the same formula holds with one exponential for each of the three small differences. On the scale $\vect{\delta}=\frac{\vect{\xi}}{\sqrt\tau}$ the excess at a double point tends to $6e^{-|\vect{\xi}|^2}$. The two limits do not commute: letting $\tau\to\infty$ first gives six, while letting the collision occur first gives twelve.

\section{Regular dynamics and the approach to a collision}\label{regular}
Before analysing a collision we ask what can be said about the motion along the flat directions while all gaps stay open. The answer is a bound on the acceleration of the diagonal path in terms of the gaps and of the transverse energy, which degenerates precisely as a gap closes. Let $\mathfrak t$ denote the diagonal skew-Hermitian traceless matrices. In this section we keep the torus and lattice of Section~2, divide the $L^2$ pairing by the volume $(2\pi)^3$, and use $-2\operatorname{tr}(XY)$ on $\mathfrak{su}(3)$, so that each real root $\alpha(i\operatorname{diag}u)=u_a-u_b$ has unit dual norm; $\alpha^\sharp$ denotes its metric dual. We identify ${\vect{p}}\in\mathfrak t^3$ with the constant connection $H({\vect{p}})=\sum\limits {\vect{p}}_j \dif x^j$ and, for ${\vect{k}}=\vect n+\alpha({\vect{p}})$, set
\[
 K({\vect{p}})=\overline{\operatorname{conv}}\left(\{0\}\cup
 \left\{\frac{\alpha^\sharp\otimes {\vect{k}}}{|{\vect{k}}|^2}:
 \alpha>0,\ n\in\mathbb Z^3\right\}\right),\qquad d({\vect{p}})=\min_{\alpha>0,n}|{\vect{k}}|.
\]
The ordering $a<b$ selects one root per real two-plane. The following result holds equally for $SU(2)$, with its single positive root.

\begin{theorem}[Conditional force bound]\label{force}
As $\e\downarrow0$, consider smooth solutions on a fixed compact time interval $I$ in a moving gauge,
\[
 {\form{V}}=\dot {\form{A}}-\dif_{\form{A}}\psi,\qquad
 (\partial_t+[\psi,\cdot]){\form{V}}=-\e^{-2}\dif_{\form{A}}^*{\form{F}}_{\form{A}},\qquad \dif_{\form{A}}^*{\form{V}}=0 .
\]
Suppose the conserved energies $\mathcal E_\e=\frac{\|{\form{V}}\|_2^2+\e^{-2}\|{\form{F}}_{\form{A}}\|_2^2}{2}$ tend to $\mathcal E$. Assume smooth representations
\[
 {\form{A}}=H({\vect{p}}_\e)+{\vect{b}},\quad \dif_{H({\vect{p}}_\e)}^*{\vect{b}}=0,\quad {\vect{b}}\perp H(\mathfrak t^3),\quad
 d({\vect{p}}_\e)\ge d_*>0,\quad \sup_t\|{\vect{b}}\|_{H^1}\le\delta ,
\]
where ${\vect{p}}_\e$ stays bounded, $\delta$ is sufficiently small for this chart and $\psi$ has zero mean Cartan component. Then ${\vect{b}}=O(\e)$ uniformly in $H^1$ and along a subsequence ${\vect{p}}_\e\to {\vect{q}}$ in $C^1$, ${\vect{q}}\in W^{2,\infty}$. Almost everywhere,
\begin{equation}\label{bound}
 -\ddot {\vect{q}}\in W K({\vect{q}}),\qquad d({\vect{q}})|\ddot {\vect{q}}|\le W,\qquad
 W=\mathcal E-\frac12|\dot {\vect{q}}|^2 .
\end{equation}
Both $\e^{-2}\|{\form{F}}_{\form{A}}\|_2^2\dif t$ and $\|{\form{V}}-H(\dot {\vect{q}})\|_2^2\dif t$ converge weakly to $W\,\dif t$.
\end{theorem}
\begin{proof}
The argument has three steps: coercivity in the slice shows that the transverse field and the gauge parameter are small; the momentum along the flat directions is then shown to be Lipschitz, with derivative given by the transverse energies; finally a virial identity identifies the limit of the magnetic energy.

Suppress the subscript on ${\vect{p}}$, put $H=H({\vect{p}})$, and define the momentum ${\vect{P}}$ by
$\langle {\vect{P}},{\vect{u}}\rangle=\langle {\form{V}},H({\vect{u}})\rangle_{L^2}$ for constant ${\vect{u}}\in\mathfrak t^3$. The covariant Bianchi identity $(\partial_t+[\psi,\cdot]){\form{F}}_{\form{A}}=\dif_{\form{A}} {\form{V}}$ gives energy conservation. The zero Fourier coefficient of the Cartan part of ${\vect{b}}$ vanishes, and on each root plane the Coulomb condition makes every polarization perpendicular to its shifted frequency, whose length is bounded below. Since ${\vect{p}}$ is bounded, Fourier expansion gives
\[
 \|{\vect{b}}\|_{H^1}\le c\|\dif_H {\vect{b}}\|_2
 \le c\big(\|{\form{F}}_{\form{A}}\|_2+c'\|{\vect{b}}\|_{H^1}^2\big),\qquad
 \|\psi\|_{H^1}\le c\|\dif_H\psi\|_2 
\]
where we used ${\form{F}}_{\form{A}}=\dif_H {\vect{b}}+\frac12[{\vect{b}}\wedge {\vect{b}}]$ and $H^1\hookrightarrow L^4$. Since $\|{\form F}_{\form A}\|_2=O(\e)$ by the energy bound, absorbing the quadratic term gives $\|{\vect{b}}\|_{H^1}=O(\e)$.

To control the gauge parameter, project $\dot {\vect{b}}={\form{V}}+\dif_{\form{A}}\psi-\dot H$ onto the flat directions; this gives $|\dot {\vect{p}}-{\vect{P}}|\le c\|{\vect{b}}\|_2\|\psi\|_2$. Differentiating the Coulomb condition $\langle {\vect{b}},\dif_H f\rangle=0$ for fixed $f$ gives $\langle\dot {\vect{b}},\dif_Hf\rangle+\langle {\vect{b}},[\dot H,f]\rangle=0$, into which we insert the same expression for $\dot{\vect b}$. Here $\langle\dot H,\dif_Hf\rangle=\langle \dif_H^*\dot H,f\rangle=0$ since $\dot H$ is constant and diagonal, $\langle {\form{V}},\dif_Hf\rangle=\langle \dif_{\form{A}}^*{\form{V}},f\rangle-\langle {\form{V}},[{\vect{b}},f]\rangle=-\langle {\form{V}},[{\vect{b}},f]\rangle$ by Gauss' law, and $\langle \dif_{\form{A}}\psi,\dif_Hf\rangle=\langle \dif_H\psi,\dif_Hf\rangle+\langle[{\vect{b}},\psi],\dif_Hf\rangle$. Setting $f=\psi$ at the chosen time yields
\[
 \|\dif_H\psi\|_2^2=-\langle {\vect{b}},[\dot H,\psi]\rangle
 +\langle {\form{V}},[{\vect{b}},\psi]\rangle-\langle[{\vect{b}},\psi],\dif_H\psi\rangle .
\]
Since $\|[{\vect{b}},\psi]\|_2\le c\|{\vect{b}}\|_3\|\psi\|_6$, absorption gives $\|\psi\|_{H^1}\le c\e(|\dot {\vect{p}}|+\|{\form{V}}\|_2)$. Thus $\dot {\vect{p}}=O(1)$, $\psi=O(\e)$ in $H^1$ and $\dot {\vect{p}}-{\vect{P}}=O(\e^2)$.

We now compute the force on the flat directions. Identify each real root plane isometrically with $\mathbb C$, oriented so that the Cartan action is multiplication by $i\alpha$, write ${\vect{z}}_{\alpha n}$ for the three complex Fourier coefficients of its one-form at $\vect n$, and set $w_{\alpha n}=\frac{|{\vect{k}}|^2|{\vect{z}}_{\alpha n}|^2}{\e^2}$. Pair the field equation with $H({\vect{u}})$ for $|{\vect{u}}|=1$. Since $\dif_{\form{A}} H({\vect{u}})=[{\vect{b}}\wedge H({\vect{u}})]$ and $H({\vect{u}})$ is constant with bounded norm, the two errors satisfy
\[
\begin{aligned}
 |\langle [\psi,{\form{V}}],H({\vect{u}})\rangle|&\le c\|\psi\|_2\|{\form{V}}\|_2=O(\e),\\
 \e^{-2}|\langle[{\vect{b}}\wedge {\vect{b}}],\dif_{\form{A}} H({\vect{u}})\rangle|
 &\le c\e^{-2}\|{\vect{b}}\|_4^2\|{\vect{b}}\|_2=O(\e).
\end{aligned}
\]
The remaining pairing is $-\e^{-2}\langle \dif_H {\vect{b}},[{\vect{b}}\wedge H({\vect{u}})]\rangle$. Differentiating $\frac{\|\dif_H {\vect{b}}\|_2^2}{2}$ in ${\vect{p}}$ with ${\vect{b}}$ fixed gives
\[
 \dot {\vect{P}}=-\sum\limits_{\alpha>0,n}w_{\alpha n}
       \frac{\alpha^\sharp\otimes {\vect{k}}}{|{\vect{k}}|^2}+O(\e).
\]
Indeed, before differentiation the summand is $\frac{|{\vect{k}}|^2|{\vect{z}}|^2-|{\vect{k}}\cdot {\vect{z}}|^2}{2}$, and ${\vect{k}}\cdot {\vect{z}}=0$; each complex field represents both real colour directions. By orthogonality $\sum\limits w_{\alpha n}\le m_\e+O(\e)$ with $m_\e=\e^{-2}\|{\form{F}}_{\form{A}}\|_2^2$. Hence ${\vect{P}}$ is uniformly Lipschitz, and together with the estimate on $\dot {\vect{p}}-{\vect{P}}$ this gives the asserted compactness.

For the measure limits we use a virial identity. Test the equation with $\chi(t){\vect{b}}$ for a smooth compactly supported $\chi$. Before multiplication by $\chi$, the spatial pairing on the right is $-\e^{-2}\langle {\form{F}}_{\form{A}},\dif_{\form{A}}{\vect{b}}\rangle$, which equals $-m_\e+O(\e)$ because $\dif_{\form{A}} {\vect{b}}={\form{F}}_{\form{A}}+\frac12[{\vect{b}}\wedge {\vect{b}}]$. On the left we integrate by parts in $t$, use $\langle[\psi,{\form{V}}],{\vect{b}}\rangle=-\langle {\form{V}},[\psi,{\vect{b}}]\rangle$ and insert $\dot {\vect{b}}={\form{V}}+\dif_{\form{A}}\psi-\dot H$, where $\langle {\form{V}},\dif_{\form{A}}\psi\rangle=0$ by Gauss' law, $\langle {\form{V}},\dot H\rangle={\vect{P}}\cdot\dot {\vect{p}}$ and $\langle {\form{V}},[\psi,{\vect{b}}]\rangle=O(\e^2)$. This gives
\[
 \int\limits\chi m_\e\,\dif t=\int\limits\chi\langle {\form{V}},\dot {\vect{b}}+[\psi,{\vect{b}}]\rangle\,\dif t+O_\chi(\e)
 =\int\limits\chi(\|{\form{V}}\|_2^2-{\vect{P}}\cdot\dot {\vect{p}})\,\dif t+O_\chi(\e).
\]
The derivative of $\chi$ pairs ${\form{V}}$ with ${\vect{b}}=O(\e)$ and contributes only to the error. Substituting $\|{\form{V}}\|_2^2=2\mathcal E_\e-m_\e$ proves the first measure limit, and expanding the square $\|{\form V}-H(\dot{\vect q})\|_2^2$ gives the second. Uniform boundedness extends the convergence to continuous test functions up to the endpoints.

Finally, the support function $h_{\vect{u}}({\vect{p}})=\sup_{{\vect{v}}\in K({\vect{p}})}{\vect{u}}\cdot {\vect{v}}$ is continuous on the compact chart, since the tail of the generating set tends uniformly to zero. Testing $-{\vect{u}}\cdot\dot {\vect{P}}\le h_{\vect{u}}({\vect{p}})m_\e+O_{\vect{u}}(\e)$ against nonnegative functions and passing to the limit for a countable dense family of directions ${\vect u}$ proves the convex inclusion. Since every root has unit norm, the generators of $K$ have length at most $\frac{1}{d}$, which gives the scalar inequality.
\end{proof}

The transverse energy defect $W$ bounds the acceleration along the flat directions by $\frac{W}{d}$. For a single mode of frequency $\omega=|{\vect k}|$ with conserved action $J$, the classical averaged force $-J\nabla\omega$ of \cite{rubin,takens} is consistent with the inclusion. Indeed, $W=J\omega$ and $\frac{\nabla\omega}{\omega}$ is one of the generators of $K$. The inclusion alone does not select this generator or imply conservation of the action. The weak convergence ${\form{V}}\rightharpoonup H(\dot {\vect{q}})$ in $L^2(I\times T^3)$ follows from the distributional convergence of $\dot {\vect{b}}$ to zero and the bound on $\dif_{\form{A}}\psi$; strong convergence would force $W=0$ and hence affine motion. Janner \cite{janner} studies perturbed geodesics on the moduli space over a surface and their correspondence with perturbed Yang--Mills critical points. Our hypotheses concern instead time-dependent solutions on a spatial three-torus, where a nonzero transverse energy defect can drive the limiting path. The existence of a uniform moving slice is an assumption, and as $d_*\to0$ the coercivity argument loses its uniform constant. This loss of control at a closing gap is what motivates the local analysis of the following sections.

\subsection*{Sharpness in an embedded two-colour block}
The bound $d(\vect q)|\ddot{\vect q}|\le W$ cannot be improved, as an exact two-colour solution shows. Let $T_j=-\frac{i\sigma_j}{2}$ with the Pauli matrices, so that $[T_1,T_2]=T_3$ cyclically. In temporal gauge for $SU(2)$, with the Cartan coordinate along $T_3$, set
\[
 {\form{A}}=x(t)T_3\,\dif x^1+y(t)T_1\,\dif x^2 .
\]
Gauss' law holds termwise, the only nonzero curvature component is $F_{12}=xyT_2$, and substitution gives the classical quartic Yang--Mills oscillator \cite{mm},
\[
 \ddot x=-\frac{xy^2}{\e^2},\qquad \ddot y=-\frac{x^2y}{\e^2},\qquad
 \mathcal E_\e=\frac12\left(\dot x^2+\dot y^2+\frac{x^2y^2}{\e^2}\right).
\]
This is an exact invariant family of the field equations, and the slice conditions hold with $\vect p=(x,0,0)$ and $\vect b=yT_1\dif x^2$. On a common interval with $0<c\le x\le c'<\frac{1}{2}$, bounded energy gives $|y|=O(\e)$. The charged zero mode is the only term in the sum, and $m_\e=\frac{x^2 y^2}{\e^2}$. Since $-\ddot x=\frac{m_\e}{x}$, uniform convergence of $\frac{1}{x}$ and the measure limit in Theorem~\ref{force} give the first equality below for the limiting component $X$, and differentiating the quotient gives the second almost everywhere:
\[
 -X''=\frac{\mathcal E-\frac{(X')^2}{2}}{X},\qquad
 \frac{\dif}{\dif t}\left(\frac{\mathcal E-\frac{(X')^2}{2}}{X}\right)=0 .
\]
The quotient is therefore a nonnegative constant $J$. The data $x(0)=a\in\left(0,\frac{1}{2}\right)$, $\dot x(0)=v$, $y(0)=\e\sqrt{\frac{2J}{a}}$, $\dot y(0)=0$ yield $X=a+vt-\frac{Jt^2}{2}$ on an interval whose existence follows from the uniform speed bound, and uniqueness makes the extraction of a subsequence unnecessary. Since $d(\vect q)=X$, the bound is attained.

For $SU(3)$ we place this block in the upper left corner and add $i\operatorname{diag}(1,1,-2)\frac{\dif x^3}{6}$. The added term commutes with the block and keeps the two spectator gaps at least $\frac{1}{2}$, so the same equality holds for $0<X<\frac{1}{2}$.

\section{A single closing gap}\label{single}
\subsection*{One isolated polarization}
Near a closing gap the estimates of Section~\ref{regular} break down, and the relevant object becomes the transfer of a single light mode through the near-collision. The Weber equation here gives the classical large-occupation limit of the transfer law used in preheating theory \cite{kls}. Its Wronskian normalization leads to a difference of squared moduli, whereas the unitary two-level problem \cite{zener} preserves their sum. We recall it in our setting because the conventions are needed later. Consider an affine diagonal solution with one joint difference $(vt,b,0)$, $v>0$, and keep the other two joint differences locally away from the integer lattice. The homogeneous linear perturbation in the third spatial component along $X_{12}=i(E_{12}+E_{21})$ obeys Gauss' law, because the corresponding diagonal difference and its derivative vanish in that component, and the double commutator gives
\[
 \e^2\ddot h+(v^2t^2+b^2)h=0.
\]
We use the idealized affine continuation to define the transfer for this fixed Fourier label. With $s=t\sqrt{\frac{v}{\e}}$, $r=\frac{b}{\sqrt{\e v}}$ and $\omega=(s^2+r^2)^{\frac{1}{2}}$ the equation becomes $h''+\omega^2 h=0$. Let $G$ be the ratio of the limiting outgoing to incoming values of the action $\frac{h'^2+\omega^2 h^2}{2\omega}$; a uniform phase means a uniformly distributed direction of the incoming normalized oscillator data, after the free phase has been removed.
Put $p=e^{-\pi r^2}$. For a uniform incoming phase at fixed action, the asymptotic ratio satisfies
\[
 \mathbb E G=1+2p,\qquad
 G_{\min,\max}=(\sqrt{1+p}\mp\sqrt p)^2 .
\]
To prove this, put $a=\frac{i r^2}{2}$ and $\zeta=(1+i)s$; the parabolic cylinder equation $U_{\zeta\zeta}=\left(\frac{\zeta^2}{4}+a\right)U$ then becomes $h''+(s^2+r^2)h=0$. For $s>0$ the solution $f=U(a,\zeta)$ has leading term $\zeta^{-a-\frac{1}{2}}e^{-\frac{\zeta^2}{4}}$, a constant multiple of $s^{-\frac{1}{2}}\exp\left[-i\left(\frac{s^2}{2}+\frac{r^2}{2}\log s\right)\right]$, so $f$ and its conjugate are the outgoing positive- and negative-frequency solutions. The differentiated expansion fixes their common action normalization at the outgoing end. Reflection and conjugation give the corresponding normalized basis at the incoming end.

For $s<0$ the connection formula (\cite[12.2.19]{dlmf}, upper signs) gives
\[
 f=i e^{i\pi a}U(a,-\zeta)+
 \frac{\sqrt{2\pi}\,e^{i\pi\left(\frac{a}{2}-\frac{1}{4}\right)}}{\Gamma\left(\frac{1}{2}+a\right)}
 U(-a,i\zeta).
\]
Call the two coefficients $\mu$ and $\nu$, in this order. With $g(s)=\overline{f(-s)}$ at the incoming end, the coefficients of a solution in the two bases are related by
\[
 \binom{c_g}{c_{\bar g}}=
 \begin{pmatrix}\nu&\bar\mu\\ \mu&\bar\nu\end{pmatrix}
 \binom{c_f}{c_{\bar f}}
\]
since $U(-a,i\zeta)=g(s)$ for $s<0$; reflection and conjugation together preserve the Wronskian normalization. By $\left|\Gamma\left(\frac{1}{2}+iu\right)\right|^2=\frac{\pi}{\cosh(\pi u)}$ the moduli of $\mu$ and $\nu$ are $\sqrt p$ and $\sqrt{1+p}$. Because reflection reverses time orientation, in positive-frequency order the diagonal coefficient has squared modulus $1+p$ and the off-diagonal one $p$, and inverting the matrix preserves these moduli since their squared difference is one. For a real solution the two amplitudes are conjugate and the action is proportional to the squared amplitude, so
\[
 G=1+2p+2\sqrt{p(1+p)}\cos(2\phi+\theta)
\]
for a fixed phase convention $\theta$, which proves the claim. Numerically, at zero offset half the squared Frobenius norm of the normalized transfer on $[-32,32]$ gives the mean $2.99727$, against the limiting value three. In principal coordinates the limiting transfer maps a circle to an ellipse of equal area, and the squared semiaxes are the extreme gains. At zero offset the mean gain of three also follows from the linear zero-crossing case treated by Dodonov and Dodonov \cite{dod}.
The heat trace of Section~\ref{sec:heat} reproduces the same Gaussian. At closest approach, with the other roots separated and $b<\frac{1}{4}$, the choice $\tau=\frac{\pi}{\e v}$ gives $\mathbb E G-1=\frac{K_q(\tau)-6}{3}+O(e^{-c\tau})$ in the scattering limit. This is only a matching of scales: it requires the speed as input, and it holds only after averaging over the phase.

\subsection*{Allowing the background to accelerate}
The linear calculation treats the diagonal path as prescribed. To see that the result survives backreaction, we embed the mode in an exact nonlinear family. Using the two-colour generators of Section~\ref{regular}, we place the mode perpendicular to the plane of the diagonal path; interchanging spatial axes with the preceding calculation does not affect the transfer. In temporal gauge, with $\e^2\ddot {\form{A}}+\dif_{\form{A}}^*\form{F}_{\form{A}}=0$ and $\dif_{\form{A}}^*\dot {\form{A}}=0$, set
\[
 {\form{A}}=T_3(x\,\dif x^1+z\,\dif x^3)+T_1 y\,\dif x^2,\qquad {\vect{Q}}=(x,z).
\]
Gauss' law holds termwise. For homogeneous fields the force on the component ${\form A}_i$ is $\sum\limits_j[{\form{A}}_j,[{\form{A}}_j,{\form{A}}_i]]$; the two parallel components commute, and each double bracket with a perpendicular colour multiplies by minus its squared length. The reduced equations are therefore exactly
\[
 \e^2\ddot {\vect{Q}}=-y^2 {\vect{Q}},\qquad \e^2\ddot y=-|{\vect{Q}}|^2y .
\]
with conserved energy
$\frac12\bigl(|\dot {\vect{Q}}|^2+\dot y^2+\frac{|{\vect{Q}}|^2y^2}{\e^2}\bigr)$. At $y=0$ the straight path ${\vect{Q}}=(vt,b)$, $v>0$, is an exact solution, its transverse linearization is the charged zero Fourier mode above, and near the origin $|{\vect{Q}}|$ is the gap of the flat background.

In the variables $s=t\sqrt{\frac{v}{\e}}$, $r=\frac{b}{\sqrt{\e v}}$, ${\vect{Q}}=\sqrt{\e v}\,{\vect{R}}$, $y=\e^{\frac{3}{4}}v^{-\frac{1}{4}}Y$, with $\eta_v=\frac{\sqrt\e}{v^{\frac32}}$, the system becomes
\[
 {\vect{R}}''=-\eta_v Y^2{\vect{R}},\qquad Y''=-|{\vect{R}}|^2Y,\qquad
 J=\frac{\dot y^2+\frac{|{\vect{Q}}|^2y^2}{\e^2}}{2|{\vect{Q}}|}
   =\frac{Y'^2+|{\vect{R}}|^2Y^2}{2|{\vect{R}}|}.
\]
The scaled action $J$ is evaluated only at endpoints where the gap is nonzero; in the regular regime it measures the strength of the averaged force on the diagonal path.

\begin{proposition}[Nonlinear single-mode transfer]\label{one}
Fix $r$ and prescribe ${\vect{R}}(-S)=(-S,r)$, ${\vect{R}}'(-S)=(1,0)$. Take initial data
$\left(\sqrt wY,\frac{Y'}{\sqrt w}\right)=(\cos\phi,\sin\phi)$ with $w=\sqrt{S^2+r^2}$. As $S\to\infty$ and $\eta_v S^3\to0$, the phase mean and extrema of the coupled ratio $\frac{J(S)}{J(-S)}$ in scaled time differ from the displayed limiting values by
$O_r(S^{-2}+\eta_v S^3)$.
\end{proposition}
\begin{proof}
 We compare the coupled solution with the linear one in the coefficient coordinates of a fundamental matrix. Write ${\vect{R}}_0=(s,r)$. By the expansions above at both ends and compactness in between, a real fundamental matrix ${\mat{F}}$ of the linear oscillator with unit Wronskian has rows of size $O_r(\langle s\rangle^{-\frac{1}{2}})$ and $O_r(\langle s\rangle^{\frac{1}{2}})$, so the second column of ${\mat{F}}^{-1}$ is $O_r(\langle s\rangle^{-\frac{1}{2}})$. Put $(Y,Y')^t={\mat{F}} {\vect{c}}$, so that initially $|{\vect{c}}|\le K_r$ uniformly, and assume as a bootstrap hypothesis that $|{\vect{c}}|\le 2K_r$ and $|{\vect{R}}-{\vect{R}}_0|\le1$. Then $|{\vect{R}}''|\lesssim_r\eta_v$, hence $|{\vect{R}}-{\vect{R}}_0|\lesssim_r\eta_v S^2$, and variation of constants gives
\[
 |{\vect{c}}'|\lesssim_r \langle s\rangle^{-1}\big||{\vect{R}}|^2-|{\vect{R}}_0|^2\big|\,|{\vect{c}}|
 \lesssim_r\eta_v S^2 .
\]
Integration over the window changes ${\vect{c}}$ by $O_r(\eta_v S^3)$, which improves both bootstrap bounds, and the relative frequency error at the exit is $O_r(\eta_v S)$. It remains to read off the action ratio. Choose real unit-Wronskian bases ${\mat{F}}_-,{\mat{F}}_+$ adapted to the incoming and outgoing ends, formed from the real and imaginary parts of the respective normalized positive-frequency solutions. With $\mat{D}_w=\operatorname{diag}\left(\sqrt w,\frac{1}{\sqrt w}\right)$, their leading expansions give $\mat{D}_w\mat{F}_\pm(\pm S)=\mat{R}_\pm+O_r(S^{-2})$ for rotations $\mat{R}_\pm$, once the orientation is fixed. The amplification is carried by the constant connection matrix $\mat{M}={\mat{F}}_+^{-1}{\mat{F}}_-$, and the normalized transfer is $\mat{R}_+\mat{M}\mat{R}_-^{-1}+O_r(S^{-2})$. The right rotation preserves the uniform input distribution, and the left one preserves the output norm, so the quadratic endpoint action has the stated error uniformly in the phase.
\end{proof}
For fixed $v$ one may take $S=\e^{-\frac{1}{8}}$: the window then shrinks in physical time while containing more and more oscillations. A uniform direction in normalized endpoint coordinates is an explicit assumption on how the mode is prepared.

\section{Two interacting modes at a triple collision}\label{triple}
At a triple collision we can excite two light modes at once, and the question becomes how they influence each other. We first find an exact finite-dimensional sector in which this question can be posed, and then compare the two modes. To check that a proposed family is invariant we use the Lie triple product $[X,Y,Z]=[[X,Y],Z]$; the Jacobi identity gives its cyclic identity and makes $Z\mapsto[X,Y,Z]$ a derivation, and the force on ${\form{A}}_i$ is the sum of $[{\form{A}}_i,{\form{A}}_j,{\form{A}}_j]$. For the finite-dimensional energy below we use half the invariant inner product of Section~\ref{regular}; this leaves the field equations unchanged.
\subsection*{An invariant family}
In temporal gauge, with $\e^2\ddot {\form{A}}+\dif_{\form{A}}^*\form{F}_{\form{A}}=0$, $\dif_{\form{A}}^*\dot {\form{A}}=0$ and $\e>0$, the equations for spatially constant matrices are
\[
 \e^2\ddot {\form{A}}_i=\sum\limits_j[{\form{A}}_j,[{\form{A}}_j,{\form{A}}_i]],\qquad \sum\limits_j[{\form{A}}_j,\dot {\form{A}}_j]=0.
\]
Write $X_{ij}=i(E_{ij}+E_{ji})$. The identities
$[X_{12},X_{23}]=E_{31}-E_{13}$ and
$[[X_{12},X_{23}],X_{23}]=-X_{12}$, together with the one obtained by exchanging the outer indices, show how the third colour direction enters the curvature without a third excited potential.
We set ${\form{A}}_1=i\operatorname{diag}(d_1,d_2,d_3)$ with $\sum\limits d_i=0$, ${\form{A}}_2=y X_{12}$ and ${\form{A}}_3=z X_{23}$. Gauss' law holds termwise. With the norm from $-\operatorname{tr}(UV)$, for which $|X_{ab}|^2=2$, and with $a=d_1-d_2$, $b=d_2-d_3$, the magnetic potential before division by $\e^2$ is
\[
 \frac12\sum\limits_{i<j}|[{\form{A}}_i,{\form{A}}_j]|^2=a^2y^2+b^2z^2+y^2z^2 .
\]
The triple products above and
$[X_{ij},[X_{ij},\form{A}_1]]=-2i(d_i-d_j)(E_{ii}-E_{jj})$
show that the force is tangent to the ansatz, so the restricted equations are exact. In the scaled variables $s=\frac{t}{\sqrt\e}$, $d_i=\sqrt\e\,D_i$, $(y,z)=\e^{\frac{3}{4}}(Y,Z)$, with $\eta=\sqrt\e$ and the signed gaps $A=D_1-D_2$, $B=D_2-D_3$, they read
\[
\begin{aligned}
 {\vect{D}}''&=2\eta(-AY^2,\ AY^2-BZ^2,\ BZ^2),\\
 Y''&=-(A^2+\eta Z^2)Y,\qquad
 Z''=-(B^2+\eta Y^2)Z .
\end{aligned}
\]
The parameter $\eta$ weights the feedback for the chosen normalization of the entrance data; it is not by itself a ratio of two actions. Rescaling both amplitudes by a common factor $c>0$ replaces $\eta$ by $c^2\eta$, so the meaningful combinations are $\eta m$ and $\eta n$, where $m,n$ are the squared normalized entrance lengths introduced in Section~\ref{long}; these are invariant under $(Y,Z,\eta)\mapsto\left(cY,cZ,\frac{\eta}{c^2}\right)$. Differentiation verifies the energy integral
\[
 \frac12|{\vect{D}}'|^2+\eta(Y'^2+Z'^2+A^2Y^2+B^2Z^2+\eta Y^2Z^2).
\]
Without the two amplitudes the diagonal background is flat, but during a coupled passage the full field generally carries curvature. By a collision we always mean a collision of the reference path; we do not claim that the full field visits the flat locus.

\subsection*{Relative phase on a growing interval}
Let $S\ge1$, and prescribe ${\vect{D}}=(-S,0,S)$, ${\vect{D}}'=(1,0,-1)$ at $s=-S$, so that the zero-coupling path is a triple collision with $A=B=s$. Choose real solutions $f,g$ of the Weber equation
\begin{equation}\label{weber}
 h''+s^2 h=0
\end{equation}
and give $Y,Z$ their respective Cauchy data at $-S$. As the interval grows we keep the data of $f,g$ at $s=0$ fixed. This convention tracks the rapid incoming phase; fixing instead the value of a phase at the moving left endpoint would in general produce a different sequence of solutions.

To isolate the direct interaction from the acceleration of the background, we solve along the computed trajectory the two \emph{companion equations}
\[
 L''+A^2L=0,\qquad N''+B^2N=0
\]
with initial data equal to those of $Y$ and $Z$. The companions feel the recorded gaps but exert no force on ${\vect{D}}$. With $\Wr(u,v)=uv'-u'v$ we define the exit determinants and the overlap
\[
 \W_{12}=\Wr(L,Y)(S),\quad \W_{23}=\Wr(N,Z)(S),\qquad
 I_S(f,g)=\int\limits_{-S}^S f^2g^2\,\dif s .
\]
Each mode is thus compared with the linear response to its own recorded gap. A different comparison, obtained by removing the quartic term and recomputing ${\vect{D}}$, is less natural at first sight but easier to simulate. Its first variation is computed below, and it is compared numerically with the recorded one in Section~\ref{num}.

\begin{proposition}[First variation for a recomputed background]\label{fixed}
Multiply the quartic potential $y^2z^2$ by $\kappa$ and keep the initial data fixed on $[-S,S]$. Let $U=\partial_\eta(Y_{\kappa=1}-Y_{\kappa=0})|_{\eta=0}$. For nonzero Weber data $f,g$ one has
\[
 \Wr(f,U)(S)=-\int\limits_{-S}^{S}f^2g^2\,\dif s<0 .
\]
\end{proposition}
\begin{proof}
On each fixed compact interval the solution depends smoothly on the parameters near zero, since the vector field is polynomial and the unperturbed solution exists there. The first variation of ${\vect{D}}$ does not depend on $\kappa$, because the diagonal equation already carries a factor $\eta$. Subtracting the differentiated equations therefore gives $U''+s^2U=-g^2f$ with zero initial data, whence $\Wr(f,U)'=-g^2 f^2$. The integral is positive because zeros of nontrivial solutions are isolated.
\end{proof}
Dividing by $f(S)^2+f'(S)^2$ gives the difference of the exit angle derivatives in the convention $\arg(Y+iY')$; the sign says nothing about the direction of energy transfer. The proposition holds only on fixed intervals. To obtain an estimate uniform in $S$ we return to the recorded companions.
\begin{theorem}[Common signed response]\label{thm}
Let the two data vectors at zero range in a compact subset of $\R^2\setminus\{0\}$. There exist $c_0>0$ and uniform implicit constants such that, if $\eta S^3\le c_0$, the solution exists on $[-S,S]$ and
\begin{align}
 \W_{ij}&=-\eta\int\limits_{-S}^S Y^2Z^2\,\dif s+O(\eta^2),
                  &&ij=12,23,\label{self}\\
 \W_{ij}&=-\eta I_\infty(f,g)+O(\eta S^{-1}+\eta^2S^3).
                  \label{limit}
\end{align}
In particular $\W_{12}-\W_{23}=O(\eta^2)$. Both determinants are strictly negative for sufficiently small positive $\eta S^3$. The integral $I_\infty$ is finite and uniformly positive.
\end{theorem}

\begin{proof}
The proof is a bootstrap in the coefficient coordinates of the Weber equation, and we begin by recording the size of its fundamental matrix. Let ${\mat{F}}$ be the fundamental matrix of \eqref{weber} normalized to the identity at $s=0$. On the positive half-line the functions $\sqrt{s}J_{\pm\frac{1}{4}}\left(\frac{s^2}{2}\right)$ form a basis of solutions, so the large-argument Bessel expansions and their derivatives \cite{dlmf} show that the first row of ${\mat F}$ is $O(\langle s\rangle^{-\frac{1}{2}})$ and the second row $O(\langle s\rangle^{\frac{1}{2}})$; reflection and regularity at the origin extend these bounds to the whole line. Since $\det {\mat{F}}=1$, the second column of ${\mat{F}}^{-1}$ is also $O(\langle s\rangle^{-\frac{1}{2}})$.

Write $\vect{c}_u={\mat{F}}^{-1}(u,u')^t$ for the coefficient vector of a function $u$. If $u''+(s^2+\Pi)u=\Sigma$, variation of constants gives
\begin{equation}\label{var}
 |\vect{c}_u'|\le K\big(\langle s\rangle^{-1}|\Pi|\,|\vect{c}_u|+\langle s\rangle^{-\frac{1}{2}}|\Sigma|\big).
\end{equation}
As bootstrap hypotheses we assume that all four coefficient vectors are bounded by twice the largest initial norm and that $|{\vect{D}}-(s,0,-s)|\le1$. Then $|{\vect{D}}''|\le K\eta$, and double integration gives $|{\vect{D}}-(s,0,-s)|\le K\eta S^2$, so that
\[
 |A^2-s^2|+|B^2-s^2|\le K\langle s\rangle\eta S^2,\qquad
 \eta(Y^2+Z^2)\le K\frac{\eta}{\langle s\rangle} .
\]
Since $\langle s\rangle^{-2}$ is integrable, \eqref{var} shows that each coefficient vector changes by at most $K\eta(S^3+1)$. For $c_0$ small this improves the hypotheses, so the bootstrap closes by continuation and
\[
 |Y-f|+|Z-g|\le K\langle s\rangle^{-\frac{1}{2}}\eta S^3 .
\]
The comparison with the companions is much better, because $Y$ and $L$ share the same gap. For $Y-L$ we take $\Pi=A^2-s^2$ and $\Sigma=-\eta Z^2Y$ in \eqref{var}. The source contributes at most $K\eta\int\limits_\R\langle s\rangle^{-2}\dif s$, while the coefficient of $|\vect{c}_{Y-L}|$ integrates to $O(\eta S^3)$, so Gronwall's inequality with zero initial data gives
\[
 |Y-L|+|Z-N|\le K\langle s\rangle^{-\frac{1}{2}}\eta 
\]
without the factor $S^3$.

Subtracting the equations for $Y$ and $L$, and for $Z$ and $N$, gives the exact identities
\[
 \W_{12}=-\eta\int\limits_{-S}^S LY Z^2\,\dif s,\qquad
 \W_{23}=-\eta\int\limits_{-S}^S NZ Y^2\,\dif s .
\]
Replacing $L,N$ by $Y,Z$ costs $O(\eta^2\int\limits\langle s\rangle^{-2}\dif s)$, which proves \eqref{self}. Replacing the physical amplitudes by $f,g$ costs a further $O(\eta^2S^3)$, and the two omitted tails are $O\left(\frac{\eta}{S}\right)$, which proves \eqref{limit}. Finally, since nonzero solutions have isolated zeros, $I_1=\int\limits_{-1}^1 f^2g^2\,\dif s>0$, with a uniform lower bound by continuity and compactness. Keeping $I_S$ instead of $I_\infty$ in the last step proves the sign assertion for every $S\ge1$.
\end{proof}

\begin{corollary}[A shrinking physical window]
For fixed nonzero data and $S=\eta^{-\frac{1}{4}}$, both $-\frac{\W_{ij}}{\eta}$ equal $I_\infty+O(\eta^{\frac{1}{4}})$, and their difference is $O(\eta)$. The physical half-duration $\sqrt\e S=\eta^{\frac{3}{4}}$ tends to zero.
\end{corollary}
It is worth making explicit what the determinants measure. At any positive endpoint frequency $w$ use the normalized vectors $\left(\sqrt w\,u,\frac{u'}{\sqrt w}\right)$, which leave the determinant unchanged, and let $J_u$ be half their squared norm. In polar angles, $\W_{12}=2\sqrt{J_LJ_Y}\sin(\phi_Y-\phi_L)$, and similarly for the second mode. For small phase differences the determinant is therefore an amplitude-weighted measure of the phase lag. Since the companion norms are bounded above and below, the theorem shows that the small oriented angle from companion to physical solution is negative for both modes. The sines of the angles carry the inverse product of the endpoint norms, so equal determinants do not imply equal phase shifts, and even an exact determinant does not determine the action gain without further data.

\subsection*{Phase data beyond the frozen spectrum}
The leading response $I_\infty$ depends on more than the flat reference path, and a simple parity computation makes this precise. Let $e,o$ be the even and odd solutions of \eqref{weber}, with Cauchy data $(1,0)$ and $(0,1)$ at zero, and put $\alpha_0=\sqrt{\frac{2}{\pi}}\,\Gamma\left(\frac{3}{4}\right)$ and $\beta_0=2\sqrt{\frac{2}{\pi}}\,\Gamma\left(\frac{5}{4}\right)$.
For $x>0$ they have the Bessel representations
\[
 e(x)=\frac{\Gamma\left(\frac{3}{4}\right)}{\sqrt2}\sqrt x\,J_{-\frac{1}{4}}\left(\frac{x^2}{2}\right),\qquad
 o(x)=\sqrt2\,\Gamma\left(\frac{5}{4}\right)\sqrt x\,J_{\frac{1}{4}}\left(\frac{x^2}{2}\right).
\]
For $f=f_1e+f_2o$, $g=g_1e+g_2o$, parity gives
\[
 I_\infty=f_1^2g_1^2M_{40}+(f_1^2g_2^2+f_2^2g_1^2+4f_1f_2g_1g_2)M_{22}
             +f_2^2g_2^2M_{04},\quad M_{ij}=\int\limits_\R e^io^j\,\dif s .
\]
In particular, if $\tilde g=g_1e-g_2o$, then $I_\infty(f,g)-I_\infty(f,\tilde g)=8f_1f_2g_1g_2M_{22}$, which is nonzero whenever all four coefficients are. Changing the sign of $g_2$ leaves both data norms at zero and the entire flat reference path unchanged, yet it changes the response. This is a precise limitation of spectral prediction. Note that these norms describe Cauchy data at the crossing, not an action, which is undefined at zero frequency.

\section{Second-order splitting and cancellation}\label{split}
The two determinants share their $O(\eta)$ term, so their difference is $O(\eta^2)$. To decide whether it can be smaller, we must retain the causal dependence of each oscillator on the other. This dependence is encoded by the Green kernel of the Weber equation and an ordered quadratic form,
\[
 G(s,t)=o(s)e(t)-e(s)o(t),\qquad
 Q_S(h)=\int\limits_{-S}^S\int\limits_{-S}^s G(s,t)h(s)h(t)\,\dif t\,\dif s 
\]
where $G(t,t)=0$ and $\partial_s G(t,t)=1$. Only the ordered triangle $t<s$ enters; over the whole square the integral would vanish by antisymmetry. We define
\[
 B_S(f,g)=Q_S(f^2g)-Q_S(fg^2),\qquad
 \Delta_\eta=\W_{12}-\W_{23}.
\]
The scalar $B_S$ should not be confused with the diagonal gap $B$ of Section~\ref{triple}. With infinite endpoints the same integrals define $Q_\infty$ on cubic products and $B_\infty$.

\begin{theorem}[Uniform second-order law]\label{second}
Under the hypotheses of Theorem~\ref{thm}, for positive $\eta$,
\begin{align}
 \frac{\Delta_\eta}{\eta^2} &= B_S(f,g)+O(\eta S^3)\label{finiteB}\\
                    &= B_\infty(f,g)+O(S^{-1}+\eta S^3).\label{infiniteB}
\end{align}
In particular, for fixed data on growing windows with $\eta S^3\to0$, $\Delta_\eta=o(\eta^2)$ exactly when $B_\infty(f,g)=0$. For fixed $S$, $B_S=0$ gives $\Delta_\eta=O_S(\eta^3)$.
\end{theorem}
\begin{proof}
We expand the exact determinant identities of the previous proof to second order. With $U_\eta=\frac{Y-L}{\eta}$ and $V_\eta=\frac{Z-N}{\eta}$ they give, without any truncation,
\begin{equation}\label{scaledexact}
 \frac{\Delta_\eta}{\eta^2}
 =\int\limits_{-S}^S (U_\eta YZ^2-V_\eta ZY^2)\,\dif s .
\end{equation}
The scaled differences solve
\[
 U_\eta''+A^2U_\eta=-YZ^2,\qquad
 V_\eta''+B^2V_\eta=-ZY^2
\]
with zero data at $-S$, and at zero coupling their solutions are
\[
 U_0(s)=-\int\limits_{-S}^s G(s,t)f(t)g(t)^2\,\dif t,\qquad
 V_0(s)=-\int\limits_{-S}^s G(s,t)g(t)f(t)^2\,\dif t .
\]
Substituting these into \eqref{scaledexact}, extended continuously to $\eta=0$, gives $B_S$ with the stated order of subtraction.

It remains to estimate the error. By Theorem~\ref{thm}, $|U_\eta|+|V_\eta|\lesssim\langle s\rangle^{-\frac{1}{2}}$, and $U_\eta-U_0$ satisfies the Weber equation with forcing
\[
 (s^2-A^2)U_\eta-(YZ^2-fg^2)
\]
of magnitude at most a constant times $\eta S^2\langle s\rangle^{\frac{1}{2}}+\eta S^3\langle s\rangle^{-\frac{3}{2}}$. Multiplying by $\langle s\rangle^{-\frac{1}{2}}$ and integrating over the window, \eqref{var} gives
\[
 |U_\eta-U_0|+|V_\eta-V_0|\lesssim \eta S^3\langle s\rangle^{-\frac{1}{2}}
\]
so the error in the integrand of \eqref{scaledexact} is $O(\eta S^3\langle s\rangle^{-2})$. For \eqref{infiniteB} note that $|G(s,t)|\lesssim(\langle s\rangle\langle t\rangle)^{-\frac{1}{2}}$; together with the two cubic factors this gives an integrable majorant proportional to $\langle s\rangle^{-2}\langle t\rangle^{-2}$ for each double integral, whose mass outside the square is $O(S^{-1})$.
\end{proof}

\subsection*{Which inputs cancel?}
Theorem~\ref{second} reduces the question of cancellation to the zero set of $B_S$. Fix $S\in[1,\infty]$, write $Q=Q_S$ and $\mathcal B$ for the associated coefficient, and for nonzero input shapes $f,g$ put $P=Q(f^2g)$ and $R=Q(fg^2)$. Since $Q$ is quadratic,
\begin{equation}\label{tuning}
 \mathcal B(f,\lambda g)=\lambda^2(P-\lambda^2 R).
\end{equation}
Hence a positive amplitude ratio giving cancellation exists exactly when $PR>0$, in which case it is unique and equal to $\sqrt{\frac{P}{R}}$, or when $P=R=0$, in which case every ratio works. The criterion does not require the causal quadratic form to be definite. Two mechanisms produce cancellation for structural reasons.

\paragraph{Exact symmetry.}
If $g=\pm f$, the equations are invariant under the exchange of $Y,Z$ and of $A,B$, with the appropriate sign; in diagonal variables the exchange sends $(D_1,D_2,D_3)$ to $(-D_3,-D_2,-D_1)$. By uniqueness $A=B$, $Z=\pm Y$ and $N=\pm L$, so $\Delta_\eta=0$ exactly on the whole common interval of existence.

\paragraph{Reflection.}
Let $(\mathcal Rh)(s)=h(-s)$. The substitution $(s,t)\mapsto(-t,-s)$ preserves the ordered triangle, and $G(-t,-s)=G(s,t)$, so $Q(\mathcal Rh)=Q(h)$. If $g=\pm\mathcal R f$, the two cubic products are reflections of each other up to sign, and $B_S=0$ for every $S$, including $S=\infty$. By \eqref{finiteB} the difference is then $O(\eta^3S^3)$ on growing windows. This cancellation relies on the symmetric interval; the initial-value problem for the moving background has no corresponding time symmetry.

\paragraph{A general test with four basis functions.}
Beyond these two mechanisms, the zero set can be found by finite linear algebra. Let $h=(e^3,e^2o,eo^2,o^3)^t$ and let $\mathsf T$ represent $Q$ in this basis, $\mathsf T_{ij}=\frac{Q(h_i+h_j)-Q(h_i)-Q(h_j)}{2}$. By reflection $\mathsf T_{ij}=0$ when $i+j$ is odd. For $f=f_1e+f_2o$ and $g=g_1e+g_2o$ put
\[
 {\vect{\gamma}}(f,g)=(f_1^2g_1,\ f_1^2g_2+2f_1f_2g_1,\ 2f_1f_2g_2+f_2^2g_1,\ f_2^2g_2)^t .
\]
Then ${\vect\gamma}(f,g)$ is the coordinate vector of $f^2g$ in this basis, $P={\vect{\gamma}}(f,g)^t\mathsf T {\vect{\gamma}}(f,g)$, and $R={\vect{\gamma}}(g,f)^t\mathsf T {\vect{\gamma}}(g,f)$. The six independent entries of $\mathsf T$ therefore decide cancellation for all data, including zeros unrelated to reflection.

\begin{proposition}[Continuation of an amplitude zero]\label{continuation}
For fixed $S$ and $PR>0$, the positive zero in \eqref{tuning} extends locally to a unique smooth function $\lambda(\eta)$ giving exact equality of the two determinants for the full coupled system.
\end{proposition}
\begin{proof}
Adjoin the equations for $U_\eta,V_\eta$ to the physical system; their zero initial conditions remove the apparent singularity at $\eta=0$. On a fixed compact interval, smooth dependence on parameters then gives a smooth extension of the right-hand side of \eqref{scaledexact} in $(\eta,\lambda)$, locally also for negative $\eta$. Its derivative in $\lambda$ at $(0,\lambda_*)$ is $-2\lambda_*P\ne0$, and the implicit function theorem applies. Only the branch with $\eta>0$ is physically relevant.
\end{proof}

\subsection*{Sharpness and a cancellation at fixed input norms}
\begin{theorem}[Nonzero splitting and a simple cancellation]\label{sharp}
For $8\le S\le\infty$ one has $B_S(e,o)<-3.5$. Thus the order $\eta^2$ of the determinant difference is attained in the growing-window limit. At $S=8$ there are also nonproportional unit inputs, unrelated by reflection, for which $B_8=0$. Their cancellation continues locally to exact equality at positive coupling by adjusting one input angle.
\end{theorem}
\begin{proof}
For inputs of definite parity the ordered form reduces to single integrals over the half-line. Let $H(s)=\int\limits_0^s e^2o^2\,\dif t$. Splitting the ordered triangle into the two triangles where $s,t$ have the same sign and the rectangle where they have opposite signs gives
\begin{align*}
 Q_S(h_{\rm even})&=4\int\limits_0^S o(s)h_{\rm even}(s)
               \int\limits_0^s e(t)h_{\rm even}(t)\,\dif t\,\dif s,\\
 Q_S(h_{\rm odd})&=-4\int\limits_0^S e(s)h_{\rm odd}(s)
               \int\limits_0^s o(t)h_{\rm odd}(t)\,\dif t\,\dif s .
\end{align*}
Indeed, with $a=eh$ and $b=oh$ the positive triangle contributes $\int\limits_0^S(b\int\limits_0^s a-a\int\limits_0^s b)\,\dif s$, its reflection contributes the same, and the rectangle contributes $\pm2(\int\limits_0^S a)(\int\limits_0^S b)$, with the positive sign for even $h$. In particular,
\[
 B_S(e,o)=-4\int\limits_0^S eo(e^2+o^2)H\,\dif s .
\]
Since the integrand changes sign, a rigorous bound needs some care. The rational enclosures in Appendix~\ref{cert} give $B_8<-3.71$, and the possible increase beyond $S=8$ is less than $0.092$, which proves the first assertion.

For the cancellation, let $g_t=\frac{e+to}{\sqrt{1+t^2}}$. Parity and expansion give
\[
 B_8(e,g_t)=\frac{t^2}{(1+t^2)^2}
 \left[L_*+t^2(\mathsf T_{22}-\mathsf T_{33})\right],\qquad
 L_*=\mathsf T_{11}-3\mathsf T_{22}-2\mathsf T_{13}
\]
where $\mathsf T$ is taken at $S=8$ and indexed from one. The appendix gives $0.543<L_*<0.545$ and $\mathsf T_{33}-\mathsf T_{22}>3.71$, so the positive root
$t_*=\sqrt{\frac{L_*}{\mathsf T_{33}-\mathsf T_{22}}}$ is simple, finite and nonzero. Since $\mathcal R e=e$, the input $g_{t_*}$ is neither proportional to $e$ nor related to it by reflection. The implicit function argument of Proposition~\ref{continuation}, with $t$ in place of $\lambda$, continues the zero to positive coupling and preserves both input norms.
\end{proof}

\section{Exact area and passage on a fixed physical interval}\label{long}
The expansion of Section~\ref{split} compares the diagonal histories with a straight path, and its error grows with the phase accumulated by either oscillator. In this section we keep the two recorded histories instead. This yields an exact identity and estimates on a longer time scale. We retain the diagonal initial data of Section~\ref{triple}, but let the two normalized input vectors
\[
 {\vect{a}}_-=\left(\sqrt S\,Y,\frac{Y'}{\sqrt S}\right)^t\big|_{-S},\qquad
 {\vect{b}}_-=\left(\sqrt S\,Z,\frac{Z'}{\sqrt S}\right)^t\big|_{-S}
\]
vary in a fixed bounded set; this includes the Weber preparations of Theorem~\ref{thm}. We write $m=|{\vect{a}}_-|^2$ and $n=|{\vect{b}}_-|^2$ for twice the incoming scaled actions.

\subsection*{The signed area of a closed curve}
For $C=A,B$ let ${\mat{F}}_C$ be the fundamental matrix of $u''+C^2u=0$ with ${\mat{F}}_C(-S)=\operatorname{diag}\left(\frac{1}{\sqrt S},\sqrt S\right)$, now built on the recorded gap. Write its first row as $(u_C,v_C)$, put ${\vect{k}}_C=(v_C,-u_C)^t$, and introduce the coefficient curves and sources
\[
 {\vect{a}}={\mat{F}}_A^{-1}(Y,Y')^t,\quad {\vect{b}}={\mat{F}}_B^{-1}(Z,Z')^t,\quad
 h_A=YZ^2,\quad h_B=ZY^2,\quad I=\int\limits_{-S}^S Y^2Z^2\,\dif s .
\]
For a plane curve ${\vect{a}}$ let $\mathcal A({\vect{a}})$ be the signed area, counted with multiplicity, of the closed curve obtained by joining ${\vect{a}}(S)$ back to ${\vect{a}}_-$ with a straight chord, so that $2\mathcal A({\vect{a}})=\int\limits\det({\vect{a}}-{\vect{a}}_-,{\vect{a}}')\,\dif s$. Finally define
\[
 Q_C^{\rm rec}(h)=\int\limits_{-S}^S\int\limits_{-S}^s
 \det({\vect{k}}_C(t),{\vect{k}}_C(s))\,h(t)h(s)\,\dif t\,\dif s .
\]
The kernel depends on the actual gap $C$ through its square; the superscript distinguishes this recorded form from the Weber form $Q_S$.

\begin{proposition}[Exact area identity]\label{area}
On every interval of existence,
\begin{align*}
 \W_{12}&=-\eta I-2\mathcal A({\vect{a}}), &2\mathcal A({\vect{a}})&=\eta^2 Q_A^{\rm rec}(h_A),\\
 \W_{23}&=-\eta I-2\mathcal A({\vect{b}}), &2\mathcal A({\vect{b}})&=\eta^2 Q_B^{\rm rec}(h_B).
\end{align*}
In particular $\Delta_\eta=2(\mathcal A({\vect{b}})-\mathcal A({\vect{a}}))$ exactly.
\end{proposition}
\begin{proof}
Both fundamental matrices have determinant one, and variation of constants gives ${\vect{a}}'=\eta {\vect{k}}_A h_A$, ${\vect{b}}'=\eta {\vect{k}}_B h_B$. Since $\det({\vect{a}},{\vect{k}}_A)=-Y$ and $\det({\vect{b}},{\vect{k}}_B)=-Z$, both $\det({\vect{a}},{\vect{a}}')$ and $\det({\vect{b}},{\vect{b}}')$ equal $-\eta Y^2Z^2$. The companion $L$ has constant coordinates ${\vect{a}}_-$, so $\W_{12}=\det({\vect{a}}_-,{\vect{a}}(S))$ is the chord contribution, and subtracting it from the integral of $\det({\vect{a}},{\vect{a}}')$ leaves twice the enclosed area. Substituting ${\vect{a}}(s)-{\vect{a}}_-=\int\limits_{-S}^s {\vect{a}}'(t)\,\dif t$ turns this area into the ordered integral. The second line follows by exchange.
\end{proof}
The identity is unchanged by a constant symplectic change of either fundamental basis. It compares oriented areas and, unlike a comparison of angles, requires no division by the lengths of the endpoint vectors.

\paragraph{Relation to the Magnus expansion.}
In the language of stochastic analysis $\mathcal A({\vect{a}})$ is the L\'evy area of the coefficient path, and it has a natural interpretation in the Heisenberg algebra. Let $X=E_{12}$, $Y_*=E_{23}$, $Z_*=E_{13}$ span the strictly upper triangular real $3\times3$ matrices, put $P={\vect{a}}_1'X+{\vect{a}}_2'Y_*$, and solve $U'=PU$, $U(-S)=1$. Since $[X,Y_*]=Z_*$ is central, the Magnus series for $\log U$ terminates after its second term \cite{magnus}, and its central coordinate is
\[
 \frac12\int\limits_{t<s}\det({\vect{a}}'(s),{\vect{a}}'(t))\,\dif t\,\dif s=-\mathcal A({\vect{a}}).
\]
This can also be checked directly by multiplying triangular matrices and using $\log(1+N)=N-\frac{N^2}{2}$. The statement concerns an auxiliary Heisenberg evolution only; we do not claim that the Yang--Mills propagator itself has a terminating expansion, or that the areas define a Berry phase.

\subsection*{Uniform bounds using the two recorded gaps}
The natural size of the sources is measured by an integral over both recorded gaps. We define
\[
 \Lambda=\int\limits_{-S}^S\frac{\dif s}{\langle A(s)\rangle\langle B(s)\rangle},
 \qquad T=\eta S 
\]
since $t=\eta s$, $T$ is the physical half-duration.

\begin{theorem}[Short physical time]\label{physical}
There is $T_0>0$ depending only on the input bound such that for $S\ge1$ and $0<T\le T_0$, the solution exists throughout the window. Both gaps have slopes between $\frac{1}{2}$ and $\frac{3}{2}$, and each has a unique zero, denoted $\sigma_A,\sigma_B$. With $d=|\sigma_A-\sigma_B|$,
\begin{align}
 \Lambda&\lesssim\frac{\log(2+d)}{1+d},\qquad I\lesssim\Lambda,\label{overlap}\\
 |\W_{ij}+\eta I|&\lesssim\eta^2 I\Lambda,\qquad
 |\Delta_\eta|\lesssim\eta^2\Lambda^2 .\label{longbound}
\end{align}
Both determinants are strictly negative if both input vectors are nonzero, and the splitting obeys the recorded second-order law
\begin{equation}\label{recordedlaw}
 \Delta_\eta=\eta^2\big[Q_B^{\rm rec}(NL^2)-Q_A^{\rm rec}(LN^2)\big]
                 +O(\eta^3\Lambda^3).
\end{equation}
All constants are independent of $S$; the two recorded propagators may depend on $\eta$.
\end{theorem}

\begin{proof}
The argument is again a bootstrap, now with the recorded propagators in place of the Weber ones. We first show that the propagators behave like the Weber propagator as long as the gaps move like straight lines. Suppose that on some initial subinterval $\frac{1}{2}\le C'\le\frac{3}{2}$ and $|C''|\le1$ for each gap. We claim that the first and second rows of ${\mat{F}}_C$ are then bounded by $K\langle C\rangle^{-\frac{1}{2}}$ and $K\langle C\rangle^{\frac{1}{2}}$ respectively. Where $w=|C|\ge1$ we use the Liouville--Green variables $\frac{\dif x}{\dif s}=w$, $u=w^{-\frac{1}{2}}z(x)$ \cite[Section 2.7]{dlmf}, in which
\[
 z_{xx}+(1+r)z=0,\qquad
 r=\frac{3(w')^2}{4w^4}-\frac{w''}{2w^3}.
\]
Changing variables from $s$ to $w$ shows that $\int|r|\,\dif x$ is bounded independently of the endpoints. The energy $z_x^2+z^2$ has derivative at most $|r|(z_x^2+z^2)$ in absolute value, and at $-S$ it is bounded for each column, since $z_x=\frac{u'}{\sqrt w}+\frac{w'u}{2w^{\frac32}}$. The portion where $|C|\le1$ has length at most four and bounded coefficients, so Gronwall's inequality carries the bounds across it, and the energy estimate carries them through the remaining outer part. This proves the claim. Monotonicity of $C$ also gives $\int\limits\langle C\rangle^{-2}\,\dif s\le2\pi$, hence $\Lambda\le2\pi$ by Cauchy--Schwarz.

We now add the bootstrap hypothesis $|{\vect{a}}|,|{\vect{b}}|\le M$, where $M$ is twice a common bound for the inputs plus one. The row estimates give
\[
 |{\vect{a}}'|+|{\vect{b}}'|\lesssim_M\frac{\eta}{\langle A\rangle\langle B\rangle},
 \qquad |A''|+|B''|\lesssim_M\eta 
\]
where the second inequality uses $A''=2\eta(-2AY^2+BZ^2)$ and $B''=2\eta(AY^2-2BZ^2)$. Hence the coefficient vectors change by $O_M(\eta\Lambda)$ and each slope by $O_M(\eta S)=O_M(T)$. For $T_0$ small this improves all bootstrap inequalities, including the bound on second derivatives, which holds strictly at entry by the prescribed data, and continuation extends the bounds to the whole interval. We may also arrange $|C'-1|\le\frac{1}{4}$, so that each gap changes sign exactly once and $\langle C(s)\rangle$ is comparable to $\langle s-\sigma_C\rangle$.

The overlap $\Lambda$ is then bounded by the convolution of two reciprocal weights centred a distance $d$ apart. For $d\ge2$ we split the line into the two intervals within $\frac{d}{2}$ of either centre and the two exterior tails. On each central interval one weight is $O\left(\frac{1}{d}\right)$ while the other integrates to $O(\log(2+d))$, and the tails contribute $O\left(\frac{1}{d}\right)$. The row bounds give $I\lesssim\Lambda$.

For the area we keep the physical overlap, which gives a better bound than the crude one:
\[
 \int\limits |{\vect{a}}'|\,\dif s\lesssim\eta\int\limits |YZ|\,|Z|\langle A\rangle^{-\frac{1}{2}}\,\dif s
 \lesssim\eta\sqrt{I\Lambda}
\]
and likewise for ${\vect{b}}$. By the ordered integral, twice the absolute signed area is at most half the squared length of the path, which proves \eqref{longbound}. For nontrivial inputs $I>0$ because zeros are isolated, and since $\eta=\frac{T}{S}\le T_0$ and $\Lambda\le2\pi$, a further reduction of $T_0$ makes the remainder smaller than $\frac{\eta I}{2}$ uniformly. This gives the sign of the determinants.

Finally, $|Y-L|\lesssim\eta\Lambda\langle A\rangle^{-\frac{1}{2}}$ and similarly for $Z-N$, so that $\|{\vect{k}}_A(YZ^2-LN^2)\|_{L^1}=O(\eta\Lambda^2)$, while both vector functions have $L^1$ norm $O(\Lambda)$. Bilinearity of the ordered determinant integral gives \eqref{recordedlaw}.
\end{proof}

\paragraph{A conservative time bound.}
The constants in the proof can be made explicit. For the $M$ used above, one sufficient choice is $T_0=(100 K^4 M^2)^{-1}$ with $K=10^5$. On each outer piece $\int\limits |r|\,\dif x\le \frac{27}{16}+1$, because $\dif s\le2|\dif w|$, so the Euclidean norm of $(z,z_x)$ grows at most by the factor $\exp\left(\frac{43}{32}\right)<4$. At either endpoint the coordinate shear and its inverse have norm below two, and the transfer across the middle has norm at most $e^4$; thus $2(2\cdot4\cdot2)^2 e^4<K$ suffices for both weighted row bounds, including the conversion to $\langle C\rangle$. Each coefficient vector then changes by at most $2\pi\eta K^4 M^3$, each gap acceleration is at most $6\eta K^2M^2$, and each slope changes by at most $12TK^2M^2$, which closes the bootstrap. Each curve has length at most $\eta K^2M\sqrt{I\Lambda}$, which gives the required sign. This value of $T_0$ is, of course, far too small to cover the time windows used in the numerical experiments.

\subsection*{How unequal input actions separate the crossings}
\begin{theorem}[Separation of the two gap zeros]\label{separation}
Under Theorem~\ref{physical}, let $\sigma=\min(\sigma_A,\sigma_B)$. Then
\begin{align}
 (A-B)(\sigma)&=\frac32\eta(m-n)(S+\sigma)^2+O(\eta S),\label{firstzero}\\
 \sigma_B-\sigma_A&=\frac32\eta(m-n)S^2+
 O\big(|m-n|\eta^2 S^3+\eta S\big).\label{spacing}
\end{align}
If $|m-n|$ is bounded below by a positive constant, then $d$ is comparable to $\eta S^2$ for all sufficiently large $S$, and for fixed $0<T\le T_0$, with constants depending also on that lower bound,
\[
 |\W_{ij}|\lesssim_T\eta^2\log\left(\frac{1}{\eta}\right),\qquad
 |\Delta_\eta|\lesssim_T \eta^4\log^2\left(\frac{1}{\eta}\right)
 \quad(\eta\downarrow0).
\]
If $m=n$, then $d=O(\eta S)$. In neither case does the separation alone give a positive lower bound on the splitting.
\end{theorem}
\begin{proof}
The forces on the gaps are quadratic in the amplitudes, so before the first crossing they are governed by the incoming actions. Precisely, we first show that for $-S\le s\le\sigma$,
\[
 \left|\int\limits_{-S}^s\left(AY^2+\frac{m}{2}\right)\,\dif r\right|\lesssim1 ,
 \qquad
 \left|\int\limits_{-S}^s\left(BZ^2+\frac{n}{2}\right)\,\dif r\right|\lesssim1.
\]
For the first mode take $w=-A$ up to the point where $w=1$, or up to $\sigma$ if that comes earlier. In the Liouville--Green variables the physical equation has the extra term $\frac{\eta Z^2}{w^2}$ in $r$, whose integrated absolute size in $x$ is $O(\eta\Lambda)$ since $w\ge1$. Since $|w''|\lesssim\eta$, the other two terms accumulate at most $O\left(w^{-2}+\frac{\eta}{w}\right)$ from entry, where the transformed energy is $m+O(S^{-2})$. The energy estimate and the formula for $z_x$ therefore give
\[
 wY^2+\frac{Y'^2}{w}=m+O(w^{-2}+\eta).
\]
The error has bounded integral in $s$, since $|w^\prime|\ge\frac{1}{2}$ and $\int\limits_{-S}^{\sigma}\eta\,\dif s\le2T_0$. To separate the two terms on the left we use the virial identity
\[
 \left(\frac{YY'}{w}\right)'=\frac{Y'^2}{w}-wY^2-\frac{\eta Z^2Y^2}{w}-\frac{w'YY'}{w^2} .
\]
Here the boundary term is bounded, $YY'$ is bounded by the row estimates, and the last two terms have bounded integrals. So $\int wY^2$ and $\int\frac{Y'^2}{w}$ each equal $\frac{m}{2}\int\dif s$ up to bounded errors. The remaining piece $0\le w\le1$ before the first crossing has length at most two. This proves the estimate for the first mode, and the second follows by exchange.

Since $(A-B)''=6\eta(-AY^2+BZ^2)$, these estimates give
\[
 (A-B)'(s)=3\eta(m-n)(S+s)+O(\eta),\qquad -S\le s\le\sigma.
\]
Integrating once more, and using that the two gaps have equal values and slopes at entry, we obtain \eqref{firstzero}, the two errors contributing $O(\eta S)$. The slope bounds give $\sigma=O(\eta S^2)$, and the mean value theorem, applied to the gap that crosses second, gives $(A-B)(\sigma)=(1+O(\eta S))(\sigma_B-\sigma_A)$. This proves \eqref{spacing}. For separated input actions the comparison $d\asymp\eta S^2$ follows directly from \eqref{firstzero}, since $S+\sigma$ is comparable to $S$, and the final bounds follow by substituting $S=\frac{T}{\eta}$ into \eqref{overlap} and \eqref{longbound}.
\end{proof}
In particular, along $\eta S^2\to\tau_*<\infty$ with $S\to\infty$ and fixed $m,n$, the signed separation tends to $\frac{3\tau_*(m-n)}{2}$. This transition concerns only the location of the zeros; it does not extend the straight Weber coefficient to fixed physical times.

\paragraph{Why separation alone is insufficient.}
Even when $\eta S^2\to0$, the limit of $\frac{\Delta_\eta}{\eta^2}$ is not determined in general by the limiting separation and the two incoming actions. Take for example $\eta=S^{-4}$. The pair $\left(\frac{e}{\alpha_0},\frac{o}{\beta_0}\right)$ from Section~\ref{triple} has limiting normalized inputs of unit length, and its limiting coefficient is strictly negative: up to positive amplitude factors its two terms are $Q_\infty(e^2o)<0$ and $Q_\infty(eo^2)>0$, because the corresponding tail bounds in Appendix~\ref{cert} are $\frac{4(1.45)}8\left(0.91+\frac{2.1}{8}\right)<0.86$ and $2.1$ times this bound, which is below $1.79$ when the unrounded expression is used. The pair $\left(\frac{e}{\alpha_0},\frac{e}{\alpha_0}\right)$, with the same actions and separation, gives zero exactly. If one prefers, each input can be rescaled at entry to unit length for every $S$; the factors tend to one, so Theorem~\ref{second} gives the same limits by continuity. What distinguishes the two pairs is the phase at the crossing, and the following formula retains exactly this information.

\subsection*{Crossings at bounded separation}
When the two zeros stay close, the leading behaviour is decided by the oscillator states at the zeros; the rest of the history enters only through them. To make this precise write $X_A=Y$, $X_B=Z$, and for $C=A,B$ replace the gap by its tangent line at the zero:
\[
 C_0(s)=C'(\sigma_C)(s-\sigma_C),\qquad
 U_C''+C_0^2 U_C=0,\qquad
 (U_C,U_C')(\sigma_C)=(X_C,X_C')(\sigma_C).
\]
Let $Q_C^0$ denote the ordered integral that defines $Q_C^{\rm rec}$, but with gap $C_0$, fundamental matrix equal to the identity at $\sigma_C$, and integration over the whole line.

\begin{theorem}[Local data at nearby zeros]\label{nearby}
Under Theorem~\ref{physical}, suppose $d\le d_0$ for a fixed constant $d_0$. Then
\[
 \frac{\Delta_\eta}{\eta^2}
 = Q_B^0(U_B U_A^2)-Q_A^0(U_A U_B^2)
   +O_{d_0}(\eta^{\frac{1}{3}}+S^{-1}).
\]
Restricting both integrals to $[-S,S]$ removes the term $S^{-1}$. By Theorem~\ref{separation} this applies in particular to equal actions on a short fixed physical interval. If the signed spacing, both slopes and both oscillator states at the zeros converge as $S\to\infty$, the normalized splitting converges to the same functional of the limits.
\end{theorem}
\begin{proof}
We apply Proposition~\ref{area} with each recorded fundamental matrix renormalized at its own zero; by the row estimates this change of basis is unimodular and bounded together with its inverse. Write $r=|s-\sigma_C|$. By Theorem~\ref{physical}, and by the same outer estimate applied to the linear gap on the whole line, the first rows of both the recorded and the tangent matrices are $O(\langle r\rangle^{-\frac{1}{2}})$. Since the coefficient vectors and the data at the zeros are bounded, the physical and tangent solutions obey the same bound.

By Taylor's formula $|C^2-C_0^2|\lesssim\eta r^3$. If a recorded column or the physical state is expressed in the tangent basis, the derivative of its coefficient vector has norm at most
\[
 K\eta(1+r^3)\langle r\rangle^{-1}
\]
because variation of constants supplies one first-row factor from the inverse matrix and another from the solution; for the physical equation the additional squared frequency is $\eta$ times the square of the other oscillator, hence $O(\eta)$. Integrating from the zero in either direction, and using the separate row bounds where they are better, we find that each first row or solution differs from its tangent counterpart by at most
$K\langle r\rangle^{-\frac{1}{2}}\min\{1,\eta\langle r\rangle^3\}$.

Since $d\le d_0$, both weights are comparable to $\langle s-\sigma_A\rangle$. Each vector density in the ordered integrals is a product of four such factors, so its norm is $O_{d_0}(\langle s-\sigma_A\rangle^{-2})$, and replacing it by its tangent counterpart costs in $L^1$ at most
\[
 K_{d_0}\int\limits_{\R} \langle s-\sigma_A\rangle^{-2}\min\{1,\eta \langle s-\sigma_A\rangle^3\}\,\dif s
 =O_{d_0}(\eta^{\frac{1}{3}})
\]
as one sees by splitting at $\langle s-\sigma_A\rangle=\eta^{-\frac{1}{3}}$. By bilinearity the areas change by the same amount. By the improved slope bounds both zeros lie at distance comparable to $S$ from either endpoint, so adding the tails costs $O_{d_0}(S^{-1})$. For the convergence assertion we translate $\sigma_A$ to zero and use continuous dependence together with the integrable majorant.
\end{proof}
Together with Theorem~\ref{separation}, this gives a transition law whenever $\eta S^2$ stays bounded. The local states carry the phase accumulated before the crossings, and, as the example above shows, equal entrance actions do not determine them.

\subsection*{The coefficient for separated crossings}\label{four}
We now turn to well-separated crossings. Fix a sufficiently small $T>0$, keep $|m-n|$ bounded below, and suppose $m>n$, so that $A$ crosses first; the opposite order is obtained by exchanging the two modes and reversing the final sign. The coefficient will be expressed through the energy matrices of the linear transfer along each gap. Write ${\vect{c}}_A={\vect{a}}_-$, ${\vect{c}}_B={\vect{b}}_-$ and
\[
 {\mat{G}}_C^\pm={\mat{F}}_C(\pm S)^t
 \operatorname{diag}(|C(\pm S)|,|C(\pm S)|^{-1}){\mat{F}}_C(\pm S),
 \qquad e_C^\pm={\vect{c}}_C^t{\mat{G}}_C^\pm {\vect{c}}_C
\]
so that ${\mat{G}}_C^-$ is the identity, $e_A^-=m$ and $e_B^-=n$, while $e_C^+$ is twice the exit action of the linear transfer. We also need the bounded weights and the oriented factors
\[
 l_A=\frac{d}{A'(\sigma_A)|B(\sigma_A)|},\quad
 l_B=\frac{d}{B'(\sigma_B)|A(\sigma_B)|},\qquad
 H_C=\det({\vect{c}}_C,{\mat{G}}_C^+{\vect{c}}_C).
\]
For a general basis with unit Wronskian the oriented factor reads $\det({\mat{G}}_C^-{\vect{c}}_C,{\mat{G}}_C^+{\vect{c}}_C)$. Under ${\mat{F}}_C\mapsto {\mat{F}}_C\mat{P}$ with $\det \mat{P}=1$ the coefficient vector becomes $\mat{P}^{-1}{\vect{c}}_C$ and both columns of this determinant are multiplied by $\mat{P}^t$, so the factor does not depend on the basis. By the mean value theorem, $l_C=1+O(T)$. The coefficient in the next theorem involves only the linear transfer along the recorded gaps and their crossing data; no ordered double quadrature is required.

\begin{theorem}[Four-interval coefficient]\label{fourlaw}
Assume Theorem~\ref{physical} with fixed sufficiently small $T>0$ and $m-n$ bounded below by a positive constant. Put $p=e_A^+$ and $q=e_B^+$. As $\eta\downarrow0$ with $S=\frac{T}{\eta}$,
\begin{align}
 \Delta_\eta&=\frac{\eta^2\log^2 d}{16d^2}
 \left[\mathcal D_\eta+O_T\left(\frac{1}{\log d}\right)\right],\label{fourformula}\\
 \mathcal D_\eta&=p l_B\big[(m+p)l_A+p l_B\big] H_B
 - n l_A\big[n l_A+(n+q)l_B\big] H_A .\nonumber
\end{align}
The constants may depend on the input bounds and on the separation of the actions. The coefficient $\mathcal D_\eta$ need not converge and may oscillate. In units of $\eta^4\log^2\left(\frac{1}{\eta}\right)$ the splitting equals $\frac{\mathcal D_\eta}{16(\eta d)^2}$ up to $o(1)$.
\end{theorem}

\begin{proof}
The idea is to replace the oscillating sources by their averages on four intervals, two on each side of each zero, where the ordered area reduces to determinants of increments. By \eqref{recordedlaw} it suffices to evaluate the ordered integrals of the companion vector fields ${\vect{f}}_A={\vect{k}}_A LN^2$ and ${\vect{f}}_B={\vect{k}}_B NL^2$, since the error there is smaller than $O_T\left(\frac{\eta^2\log d}{d^2}\right)$. Write ${\mat{J}}(x,y)^t=(y,-x)^t$. If ${\vect{r}}_C$ is the first row of ${\mat{F}}_C$, then
\[
 {\vect{f}}_A={\mat{J}} {\vect{r}}_A^t {\vect{r}}_A {\vect{c}}_A\,({\vect{c}}_B^t {\vect{r}}_B^t {\vect{r}}_B {\vect{c}}_B)
\]
and similarly for $B$. The four intervals are the left and right sides of each zero on which $1\le r=|s-\sigma_C|\le \frac{d}{8}$; for small $T$ they lie inside the window. Since $S=O_T(d)$, the row bounds on the two cores and the reciprocal weights elsewhere show that the total $L^1$ mass outside these intervals is $O_T\left(\frac{1}{d}\right)$.

On each of the four intervals each mode stays on one side of its own zero, and we use the endpoint matrix of that side. There, with $w=|C|$,
\[
 {\vect{r}}_C^t {\vect{r}}_C=\frac1{2w}
 \left[{\mat{G}}_C^\pm+{\mat{U}}_C\cos(2x_C)+{\mat{V}}_C\sin(2x_C)
             +O\left(w^{-2}+\frac{\eta}{w}\right)\right],\qquad x_C'=w 
\]
where ${\mat{U}}_C,{\mat{V}}_C$ are bounded matrices, constant on that side. Indeed, after the free rotation is removed, the Liouville--Green system in the proof of Theorem~\ref{physical} changes from its endpoint value by at most a constant times $\int\limits |r_{\rm LG}|\,\dif x_C=O\left(w^{-2}+\frac{\eta}{w}\right)$, because $|C''|\lesssim\eta$, and the endpoint shear in the second coordinate is $O(S^{-2})$. Squaring the first row of the free rotation yields the stated mean and harmonics. Increasing the constant extends the estimate to $w\ge\frac{1}{2}$.

On each interval we therefore replace ${\vect{f}}_A$ by its mean
\[
 \bar {\vect{f}}_A=\frac{{\mat{J}} {\mat{G}}_A^\pm {\vect{c}}_A\,e_B^\pm}{4|A B|}
\]
with the signs chosen separately for each mode, and claim that every partial integral changes by $O_T\left(\frac{1}{d}\right)$. The algebraic errors carry an extra factor $O\left(r^{-2}+\frac{\eta}{r}\right)$ against a weight $O\left(\frac{1}{dr}\right)$, so they are harmless. The harmonics are removed by one integration by parts. On these intervals the far frequency is at least $\frac{3}{4}\cdot\frac{7d}{8}$, while the near frequency is at most $\frac{5}{4}\cdot\frac{d}{8}$; the far one is thus more than twice the near one, so every nonconstant harmonic has a phase $\Phi$ with $|\Phi'|\ge cr$ and bounded $\Phi''$. The weight $b$ and its derivative are $O\left(\frac{1}{dr}\right)$ and $O\left(\frac{1}{dr^2}\right)$, so the boundary terms $\frac{b}{\Phi'}$ are $O\left(\frac{1}{dr^2}\right)$ and $\left|\left(\frac{b}{\Phi'}\right)'\right|\lesssim \frac{1}{dr^3}$, which gives the claim on any subinterval. Restricting to $r\le\frac d8$ keeps the intervals away from the midpoint between the zeros, where the two frequencies coincide and a resonance could occur. The same argument applies to ${\vect{f}}_B$.

Extend the means by zero off the four intervals. Let ${\vect{P}}(s)=\int\limits_{-S}^s {\vect{f}}(t)\,\dif t$, let $\bar {\vect{P}}$ be the corresponding primitive of the means, and put ${\vect{E}}={\vect{P}}-\bar {\vect{P}}$. For $\mathcal Q({\vect{f}})=\int\limits\det({\vect{P}},{\vect{f}})\,\dif s$, integration by parts gives
\[
 \mathcal Q({\vect{f}})-\mathcal Q(\bar {\vect{f}})=
 \det(\bar {\vect{P}}(S),{\vect{E}}(S))+\int\limits_{-S}^S\det({\vect{E}},{\vect{f}}+\bar {\vect{f}})\,\dif s .
\]
Since $\|{\vect{E}}\|_\infty=O_T\left(\frac{1}{d}\right)$ and $\|{\vect{f}}\|_1+\|\bar {\vect{f}}\|_1=O_T\left(\frac{\log d}{d}\right)$, the error, including the endpoint term, is $O_T\left(\frac{\log d}{d^2}\right)$. On each interval the mean points in a fixed direction and so encloses no area of its own; only the increments matter. Expanding about the zero of that interval gives
\[
 \int\limits\frac{\dif s}{|AB|}=\frac{l_C}{d}\log d+O_T\left(\frac{1}{d}\right)
\]
on either side, since the relative error in the integrand is $O\left(\eta r+\frac{r}{d}\right)$.
After the common factor $\frac{\log d}{4d}$ and the rotation ${\mat{J}}$ are removed, the four increments are, up to $O_T\left(\frac{1}{\log d}\right)$,
\[
\begin{array}{c|cccc}
 & A^- & A^+ & B^- & B^+\\ \hline
 A & n l_A {\vect{c}}_A & n l_A {\mat{G}}_A^+{\vect{c}}_A & n l_B {\mat{G}}_A^+{\vect{c}}_A & q l_B {\mat{G}}_A^+{\vect{c}}_A\\
 B & m l_A {\vect{c}}_B & p l_A {\vect{c}}_B & p l_B {\vect{c}}_B & p l_B {\mat{G}}_B^+{\vect{c}}_B .
\end{array}
\]
The ordered area of a piecewise constant field is the sum of the determinants of all pairs of increments taken in time order. Forming this sum in each row and subtracting the first row from the second proves \eqref{fourformula}.
\end{proof}

\subsection*{Sharpness with fixed entrance data}
\begin{theorem}[Sign changes with fixed entrance data]\label{signsix}
Fix entrance vectors with $m,n>0$ and $m\ne n$. There exists $T_*>0$ depending on these vectors such that for every fixed $0<T<T_*$, as $\eta\downarrow0$ with $S=\frac{T}{\eta}$, the quotient
$\frac{\Delta_\eta}{\eta^4\log^2\left(\frac{1}{\eta}\right)}$ has strictly positive limsup and strictly negative liminf. In particular, neither logarithm can be removed from the bound of Theorem~\ref{separation}. We do not claim uniformity in the action ratio near equal actions or near the borderline ratios $\frac{M_B}{M_A}$ and $\frac{M_A}{M_B}$ defined in the proof.
\end{theorem}
\begin{proof}
Each mode traces a limiting curve as its incoming phase varies. We select a phase for one mode and bound the contribution of the other over its entire curve. This avoids any assumption that the two phases can be chosen independently. We first identify the energy matrix of each crossing. With ${\mat{R}}(\theta)=\exp(\theta {\mat{J}})$ and $\theta_C=\int\limits_{-S}^{\sigma_C}|C|\,\dif s$,
\[
 {\mat{G}}_C^+={\mat{R}}(\theta_C)^t {\mat{G}}_*{\mat{R}}(\theta_C)+o(1)
\]
where ${\mat{G}}_*$ is the outgoing energy matrix of the Weber equation with zero offset, written in incoming coordinates with phase origin at the zero. By Section~\ref{single} its eigenvalues are $3\pm2\sqrt2$.

To prove this, cut at $\sigma_C\pm \rho_0$ with $\rho_0$ fixed and large. In the normalized coordinates $\left(\sqrt w\,u,\frac{u'}{\sqrt w}\right)$ the two outer transfers are rotations through the actual integrated frequencies, up to $O\left(\rho_0^{-2}+\frac{\eta}{\rho_0}\right)$, by the estimate used in the proof of Theorem~\ref{fourlaw} before squaring. On the middle interval $C(\sigma_C+x)=v x+O(\eta \rho_0^2)$ with $v=C'(\sigma_C)\in[\frac{3}{4},\frac{5}{4}]$, so for fixed $\rho_0$ continuous dependence gives an $o(1)$ error in the transfer, and also in the phase integral over this interval. For the linear gap $vx$ the substitution $\xi=\sqrt v\,x$, $u=v^{-\frac{1}{4}}h(\xi)$ preserves the normalized coordinates and yields the same Weber equation for every $v$. After its two free phases are removed, it has a limiting transfer, with error $O(\rho_0^{-2})$ uniformly in $v$, again because the transformed remainder is integrable. These normalized middle transfers stay uniformly bounded in the iterated limit, and the outgoing rotation cancels in the Gram matrix. Letting $\eta\to0$ and then $\rho_0\to\infty$ proves the formula.

By exchange we may take $m>n$. Put $\varrho=\frac{n}{m}$, $\hat p=\frac{p}{m}$, $\hat q=\frac{q}{n}$ and $\hat l=\frac{l_A}{l_B}$, and divide $\mathcal D_\eta$ by the positive quantity
$m^2 n l_B^2 \hat p[(1+\hat p)\hat l+\hat p](\hat l+1+\hat q)$. This gives
\[
 \frac{H_B}{n(\hat l+1+\hat q)}
 -\varrho\,\frac{\hat l H_A}{m\hat p[(1+\hat p)\hat l+\hat p]}.
\]
Let $I_*=[3-2\sqrt2,3+2\sqrt2]$ and $h(u)=\sqrt{6u-u^2-1}$ on $I_*$. By the Cayley--Hamilton theorem the limit points of $\left(\hat p,\frac{H_A}{m}\right)$ lie on the curve $(u,\pm h(u))$, and similarly for $\left(\hat q,\frac{H_B}{n}\right)$. Every point of either curve is attained along a suitable sequence, for each mode separately. Indeed, by transversality each $\theta_C$ depends continuously on $\eta$, and by the slope bounds it diverges like $S^2$; hence it takes every prescribed value modulo $2\pi$ for arbitrarily small $\eta$. Rotation relative to the eigenaxes of ${\mat G}_*$ realizes every $u\in I_*$, and reflection gives both signs.

At $\hat l=1$ the largest possible magnitudes of the two terms, not counting the factor $\varrho$, are
\[
 M_B=\max_{I_*}\frac{h(u)}{2+u}=\sqrt{\frac{8}{17}},\qquad
 M_A=\max_{I_*}\frac{h(u)}{u(1+2u)} 
\]
the value of $M_B$ following from $8(2+u)^2-17h(u)^2=(5u-7)^2$. If $M_B>\varrho M_A$, we choose phase sequences for $B$ that maximize the first term with either sign; it then dominates whatever the phase of $A$. If $M_B<\varrho M_A$, we maximize the second term instead. Since $\hat l=1+O(T^2+\eta)$ by \eqref{weightcorrection} below, compactness preserves each strict margin for every sufficiently small fixed $T$.

\paragraph{The borderline ratio.}
It remains to treat $\varrho=\frac{M_B}{M_A}$, where the two maxima balance at $\hat l=1$ and the sign is decided by the correction to $\hat l$. Let $\hat p_*$ maximize $\frac{h(u)}{u(1+2u)}$ on $I_*$. We first show that $\hat p_*<\frac{1}{3}<\varrho$. Indeed
\[
 4u^2(1+2u)^2-h(u)^2
 =\left(4u^2+2u-\frac{3}{4}\right)^2+7\left(u-\frac{3}{14}\right)^2+\frac{13}{112}
\]
so that $M_A<2$ and $\varrho>\sqrt{\frac{2}{17}}>\frac{1}{3}$. The maximum is interior because $h$ vanishes at the endpoints, and differentiating the squared quotient gives the critical equation
$P_3(u)=2u^3-18u^2+u+1=0$. On $[\frac{1}{3},3]$ this cubic is concave, with $P_3\left(\frac{1}{3}\right)=-\frac{16}{27}$ and $P_3'\left(\frac{1}{3}\right)=-\frac{31}{3}$; on $[3,6]$ it is convex with negative values at both endpoints. Hence $P_3<0$ on $[\frac13,6]\supset[\frac13,3+2\sqrt2]$, and $\hat p_*<\frac13$.

Next we compute $\hat l$ to second order in $T$. Denoting averages over $[\sigma_A,\sigma_B]$ by bars, the mean value theorem gives the exact expression
\[
 \hat l=\frac{\overline{A'}}{A'(\sigma_A)}\frac{B'(\sigma_B)}{\overline{B'}} .
\]
Each quotient compares two slopes of the same gap. Since the terms of order $T$ cancel, we need the accelerations between the zeros more precisely. We claim that, uniformly for $\sigma_A\le s\le\sigma_B$,
\begin{equation}\label{between}
 \int\limits_{\sigma_A}^s\left(AY^2-\frac{p}{2}\right)\,\dif t=O(1),\qquad
 \int\limits_{\sigma_A}^s\left(BZ^2+\frac{n}{2}\right)\,\dif t=O(1).
\end{equation}
To see this, we first replace $Y,Z$ by $L,N$; by the weighted row and difference bounds of Theorem~\ref{physical} this costs $O(\eta d\Lambda)=O(1)$ in total, since $d\le2S$. For $A$ we then use the outgoing row expansion from the proof of Theorem~\ref{fourlaw}, and for $B$ the incoming one. The endpoint argument given there involves only one gap, so the expansion holds on the whole side where $w=|C|\ge1$. Contracting with the entrance vectors and multiplying by the signed gap gives the means $\frac{p}{2}$ and $-\frac{n}{2}$. Each oscillatory term has a bounded primitive, by integration by parts, because its phase derivative is $2w$ with $w$ monotone, and by the slope bounds the remainder integrates to $O(1+\eta\log(2+S))=O(1)$. The omitted pieces where $w<1$ have bounded length and bounded integrand. All these estimates are uniform as $T$ decreases.

Integrating $A''=2\eta(-2AY^2+BZ^2)$ forward from $\sigma_A$ and $B''=2\eta(AY^2-2BZ^2)$ backward from $\sigma_B$, and averaging, we obtain
\[
 \overline{A'}-A'(\sigma_A)=-\frac12\eta d(2p+n)+O(\eta),\qquad
 B'(\sigma_B)-\overline{B'}=\frac12\eta d(p+2n)+O(\eta)
\]
where the errors in \eqref{between} cost $O(\eta)$ even after averaging. Since the slopes are $1+O(T)$ and \eqref{spacing} gives $\eta d=\frac32(m-n)T^2+O(T^3+\eta T)$, it follows that
\begin{equation}\label{weightcorrection}
 \hat l=1+\frac12\eta d(n-p)+O(T^3+\eta)
  =1+\frac34(m-n)(n-p)T^2+O(T^3+\eta).
\end{equation}

Now choose the two phase sequences of $A$ with $\hat p\to \hat p_*$ and $\frac{H_A}{m}\to\pm h(\hat p_*)$. Along them $n-p\to m(\varrho-\hat p_*)>0$, so if $T$ is small enough to absorb the cubic error and then $\eta$ is small enough, $\hat l\ge1+cT^2$ for some $c>0$. The factor $\frac{\hat l}{\hat p((1+\hat p)\hat l+\hat p)}$ has derivative $\frac{1}{((1+\hat p)\hat l+\hat p)^2}$ in $\hat l$, which is uniformly positive near $(\hat p_*,1)$. Hence the second term exceeds $\varrho M_A=M_B$ in magnitude by at least $c' T^2$ for small $\eta$, while the first is at most $M_B+o(1)$ for every phase of $B$. The signs on the two sequences are opposite.

In all cases the positive divisor stays bounded above and away from zero. At fixed $T$ the error in \eqref{fourformula} tends to zero, so by Theorem~\ref{fourlaw} and $d\asymp_T\frac{1}{\eta}$ both signs persist for the splitting itself.
\end{proof}

\paragraph{Evaluation by phase integrals.}\label{phaseeval}
The proof leaves the phases implicit; for computations they can be made explicit. With the above convention
\[
 {\mat{G}}_*=\begin{pmatrix}3&2\sqrt2\\2\sqrt2&3\end{pmatrix}.
\]
To see this, let $c_j=\cos\left(\frac{j\pi}{8}\right)$ and $s_j=\sin\left(\frac{j\pi}{8}\right)$, and take the solutions $e,o$ of Section~\ref{triple} with the normalizations given there. After the free rotations ${\mat{R}}\left(-\frac{x^2}{2}\right)$ and ${\mat{R}}\left(\frac{x^2}{2}\right)$ are removed, by left multiplication with their inverses at the incoming and outgoing ends respectively, their normalized incoming and outgoing columns are
\[
 \mat{N}_-=\begin{pmatrix}c_1&-c_3\\-s_1&s_3\end{pmatrix}\mat{D}_0,
 \qquad
 \mat{N}_+=\begin{pmatrix}c_1&c_3\\s_1&s_3\end{pmatrix}\mat{D}_0,
 \qquad \mat{D}_0=\operatorname{diag}(\alpha_0,\beta_0)
\]
the minus signs in the second incoming column coming from odd parity. Multiplication gives ${\mat{G}}_*=(\mat{N}_+\mat{N}_-^{-1})^t(\mat{N}_+\mat{N}_-^{-1})$. For a nonzero entrance vector with polar angle $\varphi_C$, measured counterclockwise, put $\chi_C=2(\varphi_C-\theta_C)$. Then
\[
 e_C^+=e_C^-(3+2\sqrt2\sin\chi_C)+o(1),\qquad
 H_C=2\sqrt2\,e_C^-\cos\chi_C+o(1)
\]
and both quantities vanish for zero input. Substituting these expressions changes the bracket in \eqref{fourformula} only by $o(1)$. Note that they involve the actual phase integrals $\theta_C$: since these diverge, even a small relative error in them can change the sign of the result.

\section{What the spectrum determines}\label{magsection}
We now ask how much of this response is visible in spectral or gauge-invariant data. Suppose that the three joint eigenphases approach a central triple at scale $\tau^{-\frac{1}{2}}$, with differences $\frac{{\vect{\xi}}_{ab}}{\sqrt{\tau}}$ modulo the lattice. For each fixed $\lambda>0$ the Gaussian tail estimate of Section~\ref{sec:heat} gives
\[
 \lim_{\tau\to\infty}\frac{K_{q(\tau)}(\lambda\tau)-6}{6}
 =\sum\limits_{a<b} e^{-\lambda|{\vect{\xi}}_{ab}|^2}.
\]
The limiting profile determines the unordered triangle of scaled eigenphases up to Euclidean isometry. Indeed, if the right-hand side is $F(\lambda)$, the smallest squared side length is $-\lim_{\lambda\to\infty}\lambda^{-1}\log F(\lambda)$; multiplying by the corresponding exponential and letting $\lambda\to\infty$ gives its multiplicity, and we may subtract this term and repeat. Three side lengths determine a triangle, also in the collinear case, because ${\vect{\xi}}_{13}={\vect{\xi}}_{12}+{\vect{\xi}}_{23}$ in a common local lift.

A single heat time gives only the sum of three exponentials, and even the profile over all rescaled times loses the orientation of the triangle and the labels of its edges. More importantly, the whole flat reference path leaves the oscillator data free: changing the sign of one velocity, as in Section~\ref{triple}, changes the leading overlap while the reference geometry stays fixed. Recovering a static configuration is therefore a different problem from predicting a phase-sensitive response.

\subsection*{Recovering the signed response from the curved field}
This loss of information suggests the converse question: how little of the evolving magnetic field suffices to determine both signed areas? Fix the spatial axes, write $\nabla_j=\partial_j+[{\form{A}}_j,\cdot]$ in physical variables, and consider the three scalar histories
\[
 \mathcal M=\frac12\|{\form{F}}_{23}\|^2,\qquad
 \mathcal M_j=\frac12\|\nabla_j {\form{F}}_{23}\|^2\quad(j=2,3)
\]
at $t=\sqrt\e\,s$, with the norm induced by $-\operatorname{tr}(UV)$. They are invariant under all smooth gauge transformations, including spatially dependent ones, because each field inside a norm transforms by conjugation.

\begin{proposition}[Magnetic reconstruction]\label{magrec}
For the family and prescribed diagonal initial data of Section~\ref{triple}, assume $\e>0$ is known and neither oscillator vanishes identically. The pair $(\mathcal M_2,\mathcal M_3)$ determines both $\W_{12}$ and $\W_{23}$ exactly. The common first-order term in \eqref{self} requires only $\mathcal M$.
\end{proposition}
\begin{proof}
We compute in the homogeneous representative. Up to sign, the commutators of $E_{31}-E_{13}$ with $X_{12}$ and $X_{23}$ are $X_{23}$ and $X_{12}$, respectively, hence
\[
 \mathcal M=y^2z^2=\e^3 Y^2Z^2,\qquad \mathcal M_2=y^2\mathcal M,\qquad \mathcal M_3=z^2\mathcal M .
\]
Since $\mathcal M_2\mathcal M_3=\mathcal M^3$, the two derivative histories determine $\mathcal M$ as a nonnegative cube root, and the first term in \eqref{self} is $-\eta\e^{-3}\int\limits_{-S}^S \mathcal M(s)\,\dif s$.
On $\{\mathcal M>0\}$ the quotients $\e^{-\frac{3}{2}}\frac{\mathcal M_2}{\mathcal M}$ and $\e^{-\frac{3}{2}}\frac{\mathcal M_3}{\mathcal M}$ give $Y^2$ and $Z^2$. Every zero of a nontrivial oscillator is simple, by uniqueness for its scalar linear equation, so the quotients extend uniquely by continuity, even across simultaneous zeros.

With the squared amplitudes known, the diagonal equation becomes a linear initial value problem for ${\vect D}$, because $A,B$ are linear in ${\vect D}$. Once $A,B$ are recovered, the scalar equations with coefficients $A^2+\eta Z^2$ and $B^2+\eta Y^2$ determine the physical propagators. It remains to recover the initial data without taking signed square roots. Differentiating $\Upsilon=Y^2$ twice shows that the initial outer product of $(Y,Y')^T$ is
\[
 \mat{C}_Y=\left.\begin{pmatrix}
 \Upsilon & \frac{\Upsilon'}{2}\\ \frac{\Upsilon'}{2} & \frac{\Upsilon''}{2}+(A^2+\eta Z^2)\Upsilon
 \end{pmatrix}\right|_{s=-S}
\]
and $\mat{C}_Z$ is defined by interchange. Let ${\mat{U}},{\mat{V}}$ propagate the physical and companion data of the first mode from $-S$ to $S$, and put ${\mat{J}}=\left(\begin{smallmatrix}0&1\\-1&0\end{smallmatrix}\right)$. Then
\[
 \W_{12}=\operatorname{tr}({\mat{V}}^T {\mat{J}} {\mat{U}} \mat{C}_Y)
\]
since this trace is the determinant of the two propagated columns, companion first. The other mode gives $\W_{23}$ in the same way.
\end{proof}
This is an identifiability statement for exact histories; division near zeros and differentiation at an endpoint may amplify errors in practice. The spatial axes label the two measurements, so exchanging the axes exchanges their roles. The reconstruction assumes that the field has a gauge representative in the specified family.

\section{The next two terms for prescribed linear gaps}\label{finitepart}
The error term in Theorem~\ref{fourlaw} is only logarithmically smaller than the main term, so convergence is slow. To see how much of this comes from the neighbourhoods of the zeros, we compute both lower-order terms in a model case: the gaps are prescribed to be $A=s$ and $B=s-d$ on $[-d,2d]$, with separation $d>1$. With the even and odd solutions and normalizations of Section~\ref{triple}, set
\[
 L(s)=\frac{e(s)}{\alpha_0},\quad N(s)=\frac{o(s-d)}{\beta_0},\qquad
 \mathcal V(d)=d^2\big[Q_B^{\rm rec}(NL^2)-Q_A^{\rm rec}(LN^2)\big].
\]
The two bases are centred on their respective zeros. This section concerns the ordered coefficient itself; we make no claim about the next term when the gaps accelerate.

\begin{theorem}[Finite parts at two separated zeros]\label{finitepartlaw}
Write $\ell=\log d$, $c_e=-\frac12\psi\left(\frac14\right)$, $c_o=-\frac12\psi\left(\frac34\right)$, where $\psi$ denotes the digamma function. Then
\begin{align*}
 \mathcal V(d)&=-\frac18\big[(\ell+c_e-\log 2)(3\ell+c_e+2c_o-\log 2)\\
 &\hspace{47mm}+(\ell+c_o-\log 2)(3\ell+c_o+2c_e-\log 2)\big]
 +O(d^{-\frac{2}{3}}\ell^2)\\
 &=-\frac34(\ell+\ell_0)^2+\delta_0+O(d^{-\frac{2}{3}}\ell^2),\\
 \ell_0&=\frac{\gamma_{\rm E}}{2}+\frac{5\log 2}{6},\qquad
 \delta_0=\frac{\pi^2}{64}+\frac{(\log 2)^2}{12} .
\end{align*}
\end{theorem}
\noindent
After completing the square, the correction thus contains a nonzero constant $\delta_0$ as well as a shift $\ell_0$ of the logarithm. We first derive the contribution of a single Weber core and then match the cores with the outer intervals.

\subsection*{Two identities for a single Weber core}
Write ${\vect{k}}=(o,-e)^t$, $\vect{P}_e=\frac{\vect{k}e}{2\alpha_0}$ and $\vect{P}_o=\frac{\vect{k}o}{2\beta_0}$, and for a vector density ${\vect{f}}$ on an interval $I$ let
$\mathcal Q_I({\vect{f}})=\int\limits_{t<s,\ t,s\in I}\det({\vect{f}}(t),{\vect{f}}(s))\,\dif t\,\dif s$.
We denote by
\[
 {\vect{\mu}}^e_\pm=\frac{(\pm1,-\alpha_0^2)^t}{4\alpha_0},\qquad
 {\vect{\mu}}^o_\pm=\frac{(\beta_0^2,\mp1)^t}{4\beta_0}
\]
the mean coefficients of $\vect{P}_e$ and $\vect{P}_o$ as $s\to\pm\infty$, with the factor $\frac{1}{|s|}$ removed; they follow from the Bessel expansions and $\alpha_0\beta_0=\sqrt2$. Note that $\det({\vect{\mu}}^e_-,{\vect{\mu}}^e_+)=\frac{1}{8}$ and $\det({\vect{\mu}}^o_-,{\vect{\mu}}^o_+)=-\frac{1}{8}$.

\begin{proposition}\label{core}
Put $I_\rho=[-\rho,\rho]$, $h_j=\log \rho+c_j$ for $j=e,o$. Up to errors $O(\rho^{-2}(1+\log \rho)^2)$, the increments and ordered areas on $I_\rho$ are
\[
\begin{array}{c|cc}
 &\int\limits_{I_\rho}\vect{P}_j&\mathcal Q_{I_\rho}(\vect{P}_j)\\ \hline
 e&({\vect{\mu}}^e_-+{\vect{\mu}}^e_+)h_e&\frac{h_e^2}{8}\\
 o&({\vect{\mu}}^o_-+{\vect{\mu}}^o_+)h_o&-\frac{h_o^2}{8}.
\end{array}
\]
The increment errors alone are $O(\rho^{-2}(1+\log \rho))$.
\end{proposition}
\begin{proof}
The integrals of squared solutions are derivatives of Wronskians with respect to a spectral parameter, so we perturb the equation to $u''+(s^2+\lambda)u=0$, keeping the unit initial data at zero. Write $e_\lambda,o_\lambda$ for the resulting solutions and a dot for $\partial_\lambda$ at $\lambda=0$. For $r=0,1$ put $\nu=\frac{2r+1}{4}$; then the even ($r=0$) and odd ($r=1$) solutions are multiples of
\[
 s^r e^{-i\frac{s^2}{2}}\,{}_1F_1\left(\nu+\frac{i\lambda}{4}\,;\,2\nu\,;\,is^2\right).
\]
For $s>0$ its leading term is $A_\nu(\lambda)s^{-\frac{1}{2}}\cos\Phi_\nu$, with
\[
 A_\nu=\frac{2\Gamma(2\nu)e^{-\frac{\pi\lambda}{8}}}{\left|\Gamma\left(\nu+\frac{i\lambda}{4}\right)\right|},
 \qquad
 \Phi_\nu=\frac{s^2}2+\frac{\lambda}2\log s-\frac{\pi\nu}2
 -\arg\Gamma\left(\nu+\frac{i\lambda}{4}\right).
\]
In the coordinates $\left(\sqrt s\,u,\frac{u'}{\sqrt s}\right)$ the leading vector is $A_\nu(\cos\Phi_\nu,-\sin\Phi_\nu)^t$, and the error and its parameter derivatives of order $j=0,1,2$ are $O(s^{-2}(1+\log s)^j)$. To prove this we use Euler's integral for the Kummer function \cite[Sections 13.4 and 13.7]{dlmf}. With $a=\nu+\frac{i\lambda}{4}$ and real $\lambda$, the weight is $t^{a-1}(1-t)^{\bar a-1}$ on $(0,1)$ and the normalization is $\frac{\Gamma(2\nu)}{|\Gamma(a)|^2}$. The leading Fourier integral at $t=0$ is $\Gamma(a)e^{i\pi \frac{a}{2}}s^{-2a}$, and at $t=1$ it is its conjugate times $e^{is^2}$; both follow by exponential damping and the gamma integral. After smooth cutoffs at the endpoints, subtracting each leading power leaves an extra factor of the distance to the endpoint. We integrate absolutely over distances below $s^{-2}$ and by parts three times on larger dyadic shells, while the interior permits repeated integration by parts. This gives $O(s^{-2\nu-2}(1+\log s)^j)$ before the prefactor, also with the smooth multiplier $i(2t-1)$ that arises in the normalized spatial derivative. For $r=1$, differentiating $s^r$ gives an additional term $s^{-\frac{1}{2}}e^{-i\frac{s^2}{2}}{}_1F_1$ in the second coordinate, which the same endpoint bounds control by $O(s^{-2}(1+\log s)^j)$ after $j$ parameter derivatives.

Let $E_\lambda=\int\limits_0^\rho e_\lambda^2$, $O_\lambda=\int\limits_0^\rho o_\lambda^2$ and $M=\int\limits_0^\rho eo$, omitting the subscript at $\lambda=0$. The identity $\int\limits_0^\rho u^2=-\Wr(u,\partial_\lambda u)(\rho)$ and the expansion above give
\[
 E=\frac12\alpha_0^2 h_e,\quad O=\frac12\beta_0^2 h_o,\qquad
 \dot E=-\frac{\pi}4 E,\quad \dot O=-\frac{\pi}4 O,\qquad
 M=\frac12 h_e-\frac\pi8=\frac12 h_o+\frac\pi8
\]
up to the stated errors (with one logarithm for the integrals and two for their derivatives), because $\frac{\dot A_\nu}{A_\nu}=-\frac{\pi}{8}$, $\dot\Phi_\nu=\frac{h_j}{2}$ at $\rho$, and $\ddot\Phi_\nu=0$. For $M$ we use $-\Wr(o,\dot e)(\rho)$ and the relative phase $\frac{\pi}{4}$. The increments then follow by parity.

For the areas, variation of constants gives $\dot e=e\int\limits_0^s eo-o\int\limits_0^s e^2$ and $\dot o=e\int\limits_0^s o^2-o\int\limits_0^s eo$. Splitting the ordered triangle by parity as in the proof of Theorem~\ref{sharp} and integrating the products, we find exactly
\[
 \mathcal Q_{I_\rho}(\vect{P}_e)=\frac{EM-\frac{\dot E}{2}}{2\alpha_0^2},
 \qquad
 \mathcal Q_{I_\rho}(\vect{P}_o)=-\frac{OM+\frac{\dot O}{2}}{2\beta_0^2}.
\]
Substitution proves both area formulas. Note that these internal areas are of the same order as the products of increments, so they cannot be neglected.
\end{proof}

\subsection*{Matching the cores and the outer intervals}
\begin{proof}[Proof of Theorem~\ref{finitepartlaw}]
The two vector densities for the scaled ordered areas are
${\vect{f}}_A=d\,{\vect{k}}(s)L(s)N(s)^2$ and ${\vect{f}}_B=d\,{\vect{k}}(s-d)N(s)L(s)^2$.
Put $\rho=d^{\frac{1}{3}}$ and cut out the cores $|s|\le \rho$ and $|s-d|\le \rho$. On each core only the near factor oscillates on the scale of the core, so we replace the densities as follows:
\[
\begin{array}{c|cc}
  & |s|\le \rho & |s-d|\le \rho\\ \hline
 {\vect{f}}_A&\vect{P}_e(s)& 2{\vect{\mu}}^e_+ N(s)^2\\
 {\vect{f}}_B&2{\vect{\mu}}^o_- L(s)^2&\vect{P}_o(s-d)
\end{array}
\]
The primitive error on every subinterval is $O\left(\frac{\rho}{d}\right)$. Indeed, about the near zero $\sigma$ the far factor has relative weight error $O\left(\frac{|s-\sigma|}{d}+d^{-2}\right)$, against a near factor of size $O(\langle s-\sigma\rangle^{-1})$; its oscillatory harmonics have phase derivative of order $d$, and since the near factor has bounded derivative by the Weber bounds, one integration by parts suffices.

Outside the cores the scalar weight is $\Omega=\frac{d}{|s||s-d|}$, and in chronological order the mean vectors multiplying it are ${\vect{\mu}}^e_-,{\vect{\mu}}^e_+,{\vect{\mu}}^e_+$ for $A$ and ${\vect{\mu}}^o_-,{\vect{\mu}}^o_-,{\vect{\mu}}^o_+$ for $B$. Integrating $\Omega(s)(s^{-2}+(s-d)^{-2})$ shows that the Bessel remainders cost $O(\rho^{-2})$ in $L^1$. Up to constants and signs, the harmonic phases are $s^2$, $(s-d)^2$, and their sum and difference. Outside the middle half $[\frac{d}{4},\frac{3d}{4}]$ their derivatives are at least a constant times the distance $r$ to the nearest zero, and since $\Omega=O\left(\frac{1}{r}\right)$ and $\Omega'=O\left(\frac{1}{r^2}\right)$ the primitive errors are $O(\rho^{-2})$. On the middle half the weight has supremum and total variation $O\left(\frac{1}{d}\right)$, the quadratic phases have bounded Fresnel primitives, and the difference phase is linear with slope of magnitude $2d$. This handles the stationary point at $\frac{d}{2}$ at a cost $O\left(\frac{1}{d}\right)$.

Since both densities have $L^1$ norm $O(\ell)$, the primitive comparison from the proof of Theorem~\ref{fourlaw} bounds the area error by $O\left(\left(\frac{\rho}{d}+\rho^{-2}\right)\ell\right)$. For concatenated pieces the ordered area is the sum of the internal areas and of the determinants of all ordered pairs of increments. By Proposition~\ref{core}, the first core in row $A$ can therefore be replaced by two successive straight increments ${\vect{\mu}}^e_-h_e,{\vect{\mu}}^e_+h_e$, and the second core in row $B$ by ${\vect{\mu}}^o_-h_o,{\vect{\mu}}^o_+h_o$, at a cost $O(\rho^{-2}\ell^2)$ in area. The other two cells are straight and contribute $2{\vect{\mu}}^e_+h_o$ and $2{\vect{\mu}}^o_-h_e$, respectively.

The integrals of $\Omega$ over the two outer tails are each $\ell-\log \rho-\log 2+O\left(\frac{\rho}{d}\right)$, and the interval between the cores contributes $2(\ell-\log \rho)+O\left(\frac{\rho}{d}\right)$. Combining consecutive parallel increments, we are left with
\[
\begin{array}{c|cc}
 A&{\vect{\mu}}^e_-(\ell+c_e-\log 2)&{\vect{\mu}}^e_+(3\ell+c_e+2c_o-\log 2)\\
 B&{\vect{\mu}}^o_-(3\ell+c_o+2c_e-\log 2)&{\vect{\mu}}^o_+(\ell+c_o-\log 2).
\end{array}
\]
The determinant of the two increments in the second row minus that in the first row gives the stated polynomial. The reflection and duplication formulas for the digamma function give $c_e-c_o=\frac{\pi}{2}$ and $c_e+c_o=\gamma_{\rm E}+3\log 2$, and completing the square yields the second form.
\end{proof}
\paragraph{General windows and input states.}
The same calculation gives a quadratic polynomial in $\ell$ for arbitrary real Weber data and asymmetric windows. We state it in a form that avoids expanding the coefficients. Put $F_{\vect{u}}=\frac{u_1e}{\alpha_0}+\frac{u_2o}{\beta_0}$ and take $L=F_{\vect{u}}(s)$, $N=F_{\vect{v}}(s-d)$ on $[-\xi_- d,(1+\xi_+)d]$ for fixed $\xi_-,\xi_+>0$. Define
\[
 D_\pm({\vect{u}})=u_1\vect{\mu}^e_\pm+u_2\vect{\mu}^o_\pm,\quad
 g_\pm({\vect{u}})=u_1^2+u_2^2\pm\sqrt2 u_1u_2,\quad
 \mat{D}=\operatorname{diag}(h_e,h_o).
\]
Set $j=\ell-\log \rho$, $j_-=j-\log\left(1+\frac{1}{\xi_-}\right)$, $j_+=j-\log\left(1+\frac{1}{\xi_+}\right)$ with $\rho=d^{\frac{1}{3}}$. For a list $V$ of vectors put $[V]=\sum\limits_{i<k}\det(V_i,V_k)$, and form the following chronological lists, in which each row contributes one or two vectors:
\[
\begin{array}{c|cc}
 &V_A&V_B\\ \hline
\text{left}&j_-g_-({\vect{v}})D_-({\vect{u}})&j_-g_-({\vect{u}})D_-({\vect{v}})\\
0&g_-({\vect{v}})D_\pm(\mat{D} {\vect{u}})&2({\vect{u}}^t\mat{D} {\vect{u}})D_-({\vect{v}})\\
\text{middle}&2j g_-({\vect{v}})D_+({\vect{u}})&2j g_+({\vect{u}})D_-({\vect{v}})\\
d&2({\vect{v}}^t\mat{D} {\vect{v}})D_+({\vect{u}})&g_+({\vect{u}})D_\pm(\mat{D} {\vect{v}})\\
\text{right}&j_+g_+({\vect{v}})D_+({\vect{u}})&j_+g_+({\vect{u}})D_+({\vect{v}})
\end{array}
\]
Here $D_\pm$ stands for two vectors, the minus vector first. With these data in place of $e,o$ in the definition of $\mathcal V$,
\[
 \mathcal V(d)=[V_B]-[V_A]+O_{{\vect{u}},{\vect{v}},\xi_-,\xi_+}(d^{-\frac{2}{3}}\ell^2).
\]
The proof is the same as before. Because of the phase difference $\frac{\pi}{4}$, the mean of $|s|F_{\vect{u}}^2$ at either end is $\frac{g_\pm({\vect{u}})}{2}$, and $\int\limits_{I_\rho} F_{\vect{u}}^2={\vect{u}}^t\mat{D} {\vect{u}}$ to the accuracy of Proposition~\ref{core}. The mixed term in the internal area of $u_1\vect{P}_e+u_2\vect{P}_o$ vanishes under $(t,s)\mapsto(-s,-t)$, because $\vect{P}_e$ and $\vect{P}_o$ transform with opposite signs under reflection, and $\det(D_-(\mat{D} {\vect{u}}),D_+(\mat{D} {\vect{u}}))=\frac{(u_1 h_e)^2-(u_2 h_o)^2}{8}$. Hence the two increments in the core rows reproduce both the displacement and the internal area. The three outer weights integrate to $j_-,2j,j_+$ up to $O\left(\frac{\rho}{d}\right)$, with the same harmonic estimates as before. Theorem~\ref{finitepartlaw} is the case ${\vect{u}}=(1,0)^t$, ${\vect{v}}=(0,1)^t$, $\xi_-=\xi_+=1$.

\section{Numerical experiments}\label{num}

We now compare the analytical predictions with numerically computed transfer maps, integrated areas and trajectories. The input data and scripts for each comparison are included in the supplementary archive.

\subsection*{Single-mode transfer and first variation}
For the single-mode transfer at $r=0$ on $[-12,12]$, the nonlinear mean sampled over 64 equally spaced phases modulo $\pi$ changes from $2.98037$ at $\eta_v=10^{-3}$ to $2.98297$ at $\eta_v=10^{-5}$, compared with $2.98301$ at zero coupling.

To test Proposition~\ref{fixed} we take $S=8$ and initial vectors at $-S$ at angles $0.4$ and $1.1$ radians, normalized in the coordinates $\left(\sqrt S\,u,\frac{u'}{\sqrt S}\right)$ used in the action experiment below. Independent integration gives $\Wr(f,U)(S)=-11.37030309$, with a residual below $3\cdot10^{-12}$ against the positive integral, and a forward difference of the recomputed trajectories at $\eta=10^{-7}$ gives $-11.37012$.
\subsection*{Recorded and recomputed backgrounds}
\begin{figure}[htbp]
\centering\includegraphics[width=.98\linewidth]{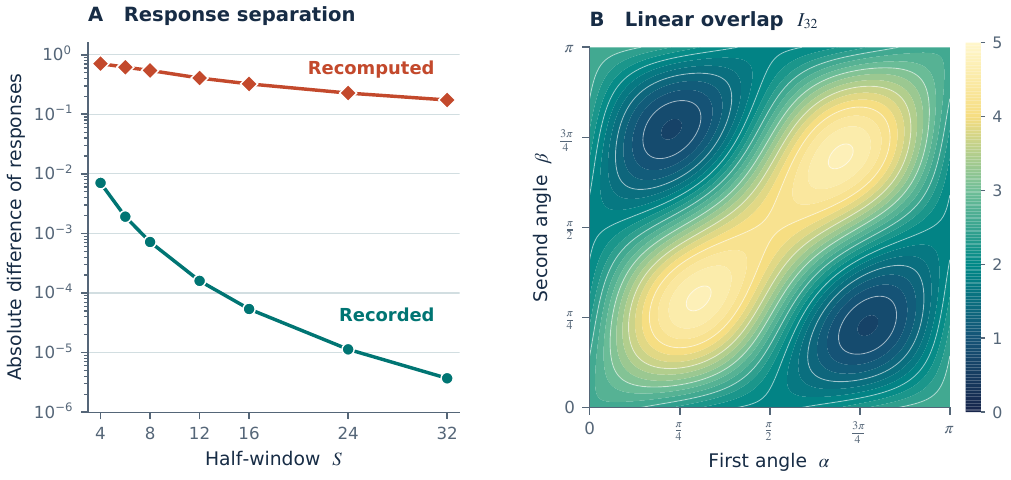}
\caption{Left, the absolute difference of the two responses after division by $-\eta$, on a logarithmic scale. Using each mode's own recorded gap suppresses the discrepancy. Right, the overlap $I_{32}$ for unit data at angles $\alpha,\beta$ at zero, with the same flat reference path throughout.}\label{fig:reciprocal}
\end{figure}

In the growing-window experiment we take $f=e$, $g=o$ and $\eta=S^{-4}$. Table~\ref{tab:recorded} reports $-\frac{\W_{ij}}{\eta}$, computed by quadrature of the exact identities. For comparison we also integrate the system with the terms $\eta Z^2Y$ and $\eta Y^2Z$ removed from the oscillator equations, letting the diagonal field evolve anew from the same data. Denoting this run by tildes, the corresponding responses are $-\frac{\Wr(\widetilde Y,Y)}{\eta}$ and $-\frac{\Wr(\widetilde Z,Z)}{\eta}$.
\begin{table}[htbp]\centering
\caption{Normalized responses $-\frac{\W_{ij}}{\eta}$ for $f=e$, $g=o$ and $\eta=S^{-4}$, compared with recorded and with recomputed gaps.}\label{tab:recorded}
\begin{tabular}{r r rr rr}
\toprule
& &\multicolumn{2}{c}{Recorded gaps}&\multicolumn{2}{c}{Recomputed gaps}\\
$S$&$I_S$&12&23&12&23\\ \midrule
4 &1.69941&1.35924&1.35218&1.65873&0.94903\\
8 &1.81370&1.62052&1.61980&1.82548&1.27993\\
16&1.87696&1.75909&1.75903&1.86936&1.54519\\
32&1.90818&1.84502&1.84501&1.90198&1.72796\\
\bottomrule
\end{tabular}
\end{table}
At $S=32$ the two recorded responses differ by $3.7\times10^{-6}$ before rounding, whereas the two recomputed responses differ by about $0.174$ (Figure~\ref{fig:reciprocal}, left). The latter include the feedback of the changed solution on both gaps. At fixed $S$ this feedback cancels at first order in $\eta$, because the diagonal force already contains $\eta$, but on growing windows it is visible. To quantify it, let $X$ be the largest difference of Weber coefficients between the two runs, over both modes and the window, and let $D_*$ be the supremum of the diagonal difference. Under the bootstrap of Theorem~\ref{thm}, subtracting the diagonal equations gives
$D_*\lesssim\eta S^2(X+D_*)$, since the weighted amplitudes are bounded. By \eqref{var} and Gronwall's inequality, using $|A^2-\widetilde A^2|\lesssim\langle s\rangle D_*$ and likewise for $B$, the oscillator differences satisfy $X\lesssim\eta+SD_*$. For $\eta S^3$ small, absorption yields $X=O(\eta)$ and $D_*=O(\eta^2 S^2)$, and comparing the recomputed oscillator with the recorded companion then costs $O(SD_*)$ in Weber coordinates. The raw determinants of the two comparisons therefore differ by $O(\eta^2 S^3)$, and the normalized recomputed spread is $O(\eta S^3)$. For $\eta=S^{-4}$ this is an upper bound of order $\frac{1}{S}$; we do not claim a nonzero limiting constant.

We used the explicit DOP853 integrator with relative tolerances $2\cdot10^{-12}$ and $3\cdot10^{-13}$ and absolute tolerances one hundredth as large. Between the two tolerances the recorded responses changed by less than $8\cdot10^{-11}$ on the seven sampled intervals, and their unscaled determinant residuals were below $4\cdot10^{-14}$. The recomputed responses changed by up to $1.5\cdot10^{-5}$, as expected when nearly parallel vectors are subtracted before division by $\eta$.

\subsection*{Testing the zero set}
At $S=8$ we evaluated the matrix of the causal quadratic form by integrating the four cubic basis functions against $e$ and $o$ together with their running primitives, and checked the resulting coefficients by independent integration of the forced difference equations at $\eta=0$. The inputs in Table~\ref{tab:zeroset} are given by their Cauchy vectors at zero: $(1,0),(0,1)$ in the first comparison and the reflected pair $\left(1,\frac{1}{2}\right),\left(1,-\frac{1}{2}\right)$ in the second. In the third we fix $f=e$, $g=e+\frac{o}{2}$ and replace $g$ by $\lambda_*g$. We obtained $P\simeq2.74710$ and $R\simeq3.53053$, hence $\lambda_*\simeq0.88209852$; the rational checks give $2.746<P<2.749$ and $3.529<R<3.532$.

\begin{figure}[htbp]\centering
\includegraphics[width=.99\linewidth]{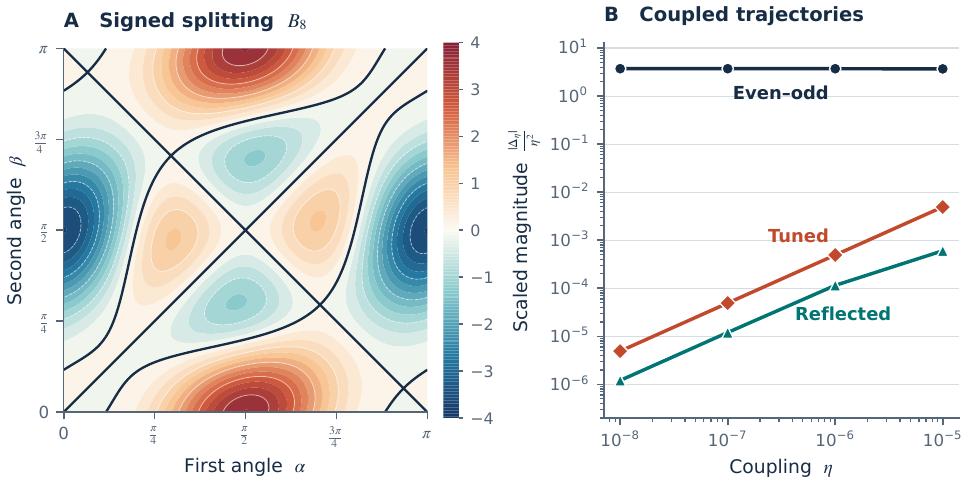}
\caption{At $S=8$ the left panel gives $B_8$ for unit data parametrized by their angles in the even--odd basis. Dark curves trace numerical zeros, including the two diagonals. The right panel uses the coupled solutions of Table~\ref{tab:zeroset}. The horizontal limit for the even--odd data contrasts with the vanishing scaled residuals for reflected and tuned data.}\label{fig:splitting}
\end{figure}

\begin{table}[htbp]\centering
\caption{Scaled splitting $\frac{\Delta_\eta}{\eta^2}$ at $S=8$ for even and odd, reflected and tuned inputs, and the amplitude $\lambda(\eta)$ on the branch of exact cancellation.}\label{tab:zeroset}
\begin{tabular}{r rrr r}
\toprule
 & \multicolumn{3}{c}{$\frac{\Delta_\eta}{\eta^2}$ at fixed inputs} & Exact-zero branch\\
$\eta$ & Even and odd & Reflected & Tuned & $\lambda(\eta)$\\
\midrule
$10^{-5}$ & $-3.688795$ & $6.040\times10^{-4}$ & $4.943\times10^{-3}$ & 0.88311340\\
$10^{-6}$ & $-3.718291$ & $1.149\times10^{-4}$ & $4.924\times10^{-4}$ & 0.88220007\\
$10^{-7}$ & $-3.721245$ & $1.203\times10^{-5}$ & $4.922\times10^{-5}$ & 0.88210868\\
$10^{-8}$ & $-3.721540$ & $1.209\times10^{-6}$ & $4.922\times10^{-6}$ & 0.88209954\\
\bottomrule
\end{tabular}
\end{table}
The last column solves \eqref{scaledexact} for the amplitude with a bracketed scalar root finder. In the separate experiment with unit-norm inputs, the positive root at zero coupling is $t_*\simeq0.38224411$, and continuation gives $0.38395903$, $0.38241708$ and $0.38226142$ at $\eta=10^{-6},10^{-7},10^{-8}$. Both continuations refer to the recorded companions. Keeping the zero-coupling value fixed generally leaves a small residual at positive coupling, as the column ``Tuned'' shows. Figure~\ref{fig:splitting} displays the zero set of $B_8$ over unit data and the scaled residuals of Table~\ref{tab:zeroset}.

\subsection*{Action as a separate observable}
The determinants measure amplitude-weighted sines of phase differences, so we test the action separately. Let the switch $\kappa$ multiply $y^2z^2$ in the magnetic potential, and write $G_1$ for the physical action ratio and $G_0$ for the recomputed comparison at $\kappa=0$.
We start at $-S$ with $S=8$, $\vect{D}=(-S,0,S)$, $\vect{D}'=(1,0,-1)$, and take
\[
 \left(\sqrt S\,Y,\frac{Y'}{\sqrt S}\right)=(\cos\phi_1,\sin\phi_1),\qquad
 \left(\sqrt S\,Z,\frac{Z'}{\sqrt S}\right)=(\cos\phi_2,\sin\phi_2)
\]
for the $12^2$ pairs of phases in $\{0,\frac{\pi}{12},\ldots,\frac{11\pi}{12}\}^2$, so that both incoming scaled actions equal $\frac{1}{2}$. At $S$ we measure the exit ratio
$G=\frac{Y'^2+A^2Y^2}{|A|}$. It uses the diagonal reference gap and excludes the shared interaction energy, so it is a diagnostic tied to the chosen gauge and sector rather than an invariant.

At zero coupling the mean of $G$ over the grid is $2.98230$. At $\eta=10^{-4}$, $10^{-3}$ and $5\cdot10^{-3}$ it is $2.98142$, $2.97406$ and $2.93301$; the largest spread over $\phi_2$ at fixed $\phi_1$, maximized over $\phi_1$, is $0.00318$, $0.02895$ and $0.17368$, and the largest difference $|G_1-G_0|$ from the comparison run is $0.00309$, $0.02988$ and $0.14185$. Maps of the first-mode action at $\eta=0.005$, both as deviations from the column means and as differences from the comparison run, are given in the supplementary material.

For the physical runs the endpoint energy residual was below $6\times10^{-11}$, and tightening the relative tolerance from $2\times10^{-10}$ to $10^{-11}$ changed the last grid by less than $3.2\times10^{-9}$. Since a maximum over a grid cannot exceed the maximum over all phases, and similarly for minima, the sampled spread is, up to integration error, a lower bound for the full spread. The uncoupled mean differs from three because the interval is finite.

\subsection*{Area and motion of the zeros}\label{exp:long}
We set ${\vect{a}}_-=(1,0)^t$, ${\vect{b}}_-=(0,1.35)^t$ and $T=0.01$, so that $m=1$ and $n=1.8225$. For each $S\in\{4,8,16,24,32,48\}$ we integrated the physical equations, both companion bases and the two interaction curves. To avoid subtracting nearly equal vectors we integrated $\frac{{\vect{a}}-{\vect{a}}_-}{\eta}$ and $\frac{{\vect{b}}-{\vect{b}}_-}{\eta}$ directly; their doubled signed areas give $Q_A^{\rm rec}$ and $Q_B^{\rm rec}$. We checked the exact identity against independent quadrature of the Wronskian derivatives and against endpoint determinants; over these runs the largest absolute residuals in the unscaled identities were below $10^{-14}$ and $3\cdot10^{-12}$, respectively. At $S=24$, tightening the relative tolerance from $2\cdot10^{-11}$ to $3\cdot10^{-13}$ changed the scaled difference obtained from the areas by less than $6\cdot10^{-9}$.

\begin{figure}[htbp]\centering
\includegraphics[width=\linewidth]{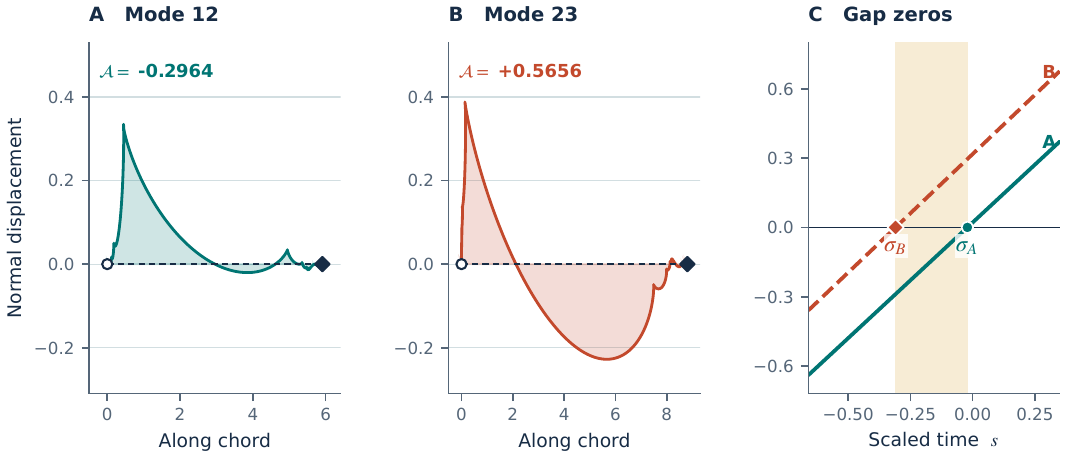}
\caption{Signed areas at $S=24$. We rotate the two scaled coefficient paths to align each closing chord with the horizontal axis. Open circles mark entry and diamonds mark exit. The vertical scale is enlarged. The signed areas are $-0.2964$ and $0.5656$, so twice their difference gives $1.7239$ before rounding. Right, the shaded strip separates the two measured gap zeros.}\label{fig:areas}
\end{figure}

At $S=24$ (Figure~\ref{fig:areas}), where $\eta S^3=5.76$ is far from small, the measured $\frac{\Delta_\eta}{\eta^2}$ is $1.72393$. The recorded-companion approximation \eqref{recordedlaw} gives $1.72527$. Across the six windows the scaled response changes sign. This finite sample does not test the subsequence assertion of Theorem~\ref{signsix}.

\begin{table}[htbp]\centering
\caption{Absolute separation of the two gap zeros in scaled time, at fixed $\eta S$ and at fixed $\eta S^2$.}\label{tab:separation}
\begin{tabular}{r rrr r}
\toprule
&\multicolumn{2}{c}{$\eta S=0.01$}&\multicolumn{2}{c}{$\eta S^2=1$}\\
$S$& $n=1.8225$ & $n=1$ & $n=1.8225$ & $n=1$\\
\midrule
32&0.384187&0.000256&1.135061&0.001786\\
64&0.767229&0.000325&1.179730&0.000133\\
96&1.151366&0.000106&1.198418&0.000221\\
\bottomrule
\end{tabular}
\end{table}
The entries of Table~\ref{tab:separation} are absolute separations of the zeros in scaled time. For $n=1$ we used $\vect{b}_-=(0,1)^t$ and kept the first vector fixed; in the unequal-action runs shown here $n>m$ and the second gap crosses first. When $\eta S^2=1$ the predicted limiting distance is $\frac{3(1.8225-1)}{2}=1.23375$, and at fixed $T$ the separation should grow linearly in $S$; both trends are visible, while for equal actions the separations remain small. The conservative bound on $T_0$ does not certify these experiments. Indeed, for $T=0.12$, $S=8$ and $n=1.8225$ the exit slope is $B'(S)\approx-0.978$, so the monotonicity used in the proof already fails, although the exact area identity of course still holds.

\paragraph{Equal actions.}
To test Theorem~\ref{nearby} we take the normalized inputs $(1,0)^t,(0,1)^t$ and let $\mathrm{Err}$ be the absolute difference between $\frac{\Delta_\eta}{\eta^2}$, obtained from the integrated Wronskian derivatives, and the finite-window formula of the theorem evaluated with the measured states at both zeros. Table~\ref{tab:equal} lists this error.
\begin{table}[htbp]\centering\small
\caption{Equal actions: error of the local formula of Theorem~\ref{nearby} and its ratio to $\eta^{\frac13}$.}\label{tab:equal}
\begin{tabular}{llrrrrrrr}\toprule
$T$ & $S$ & 8 & 16 & 24 & 32 & 64 & 96 & 128\\\midrule
$0.01$ & $\mathrm{Err}$ & 0.0825 & 0.0896 & 0.2171 & 0.3203 & 0.0722 & 0.2389 & 0.2372\\
$0.01$ & $\frac{\mathrm{Err}}{\sqrt[3]{\eta}}$ & 0.7659 & 1.0476 & 2.9070 & 4.7203 & 1.3412 & 5.0764 & 5.5479\\
$0.001$ & $\mathrm{Err}$ & 0.0018 & 0.0314 & 0.0026 & 0.1267 & 0.0575 & 0.0013 & 0.0414\\
$0.001$ & $\frac{\mathrm{Err}}{\sqrt[3]{\eta}}$ & 0.0368 & 0.7909 & 0.0760 & 4.0224 & 2.3013 & 0.0596 & 2.0840\\
\bottomrule\end{tabular}
\end{table}
Halving the quadrature step for the areas and tightening the ODE tolerance changed the errors $\mathrm{Err}$ by less than $3\cdot10^{-5}$. At $T=0.01$ and $S=32$ the local formula still underestimates the magnitude by $56\%$. The normalized errors fluctuate as the crossing phases vary, so the data neither establish the rate $\eta^{\frac13}$ nor contradict it as a uniform upper bound. We repeated the test at $T=0.01$ with both entrance angles in $\{0,\frac{\pi}{4},\frac{\pi}{2},\frac{3\pi}{4}\}$; since exchange preserves the error and equal angles give zero, this leaves six distinct pairs per window. Over $S=8,16,24,32,48,64$ the largest observed ratio $\frac{\mathrm{Err}}{\sqrt[3]{\eta}}$ was approximately $11.55$, a value that describes only the sampled phases.

\subsection*{Reconstruction from sampled magnetic data}
For the reconstruction of Section~\ref{magsection} we take $\e=0.01$, $S=2$ and 2001 equally spaced sampling times. We generated $\mathcal M,\mathcal M_2,\mathcal M_3$ from matrix commutators, discarded samples with $\mathcal M=0$, and fitted cubic splines to the two normalized ratios; the initial derivatives were obtained from a least-squares fit of a polynomial of degree seven to the first ten retained samples. For the initial vectors $(Y,Y',Z,Z')$ equal to $(1,0.2,0.7,-0.6)$, $(0,1,0.4,0.8)$ and $(0,1,0,0.6)$, the largest absolute errors in the two reconstructed determinants were at most $6.7\cdot10^{-11}$, $9.1\cdot10^{-11}$ and $5.3\cdot10^{-13}$. In a second run we supplied only $\mathcal M_2,\mathcal M_3$ and formed $\mathcal M=\sqrt[3]{\mathcal M_2}\sqrt[3]{\mathcal M_3}$ before taking ratios; the corresponding errors were below $2.3\cdot10^{-11}$, $9.5\cdot10^{-11}$ and $5.3\cdot10^{-13}$. These tests are noiseless, and the third case includes a simultaneous zero at entry. They say nothing about stability against observational noise.

\subsection*{Finite separation and the logarithmic shift}\label{bescheck}
We computed the two ordered areas of Section~\ref{finitepart} on $[-d,2d]$ by trapezoidal quadrature of their running primitives, with spacing at most $\frac{0.06}{d}$; doubling the spacing changes the normalized values in Table~\ref{tab:finite} by less than $3.1\cdot10^{-6}$. Write $V=\frac{\mathcal V(d)}{\ell^2}$. The leading approximation is $-0.75$ in every row; the second retains the linear term in $\ell$, and the third uses the full polynomial.
\begin{table}[htbp]\centering
\caption{The normalized coefficient $V=\frac{\mathcal V(d)}{\ell^2}$ compared with one, two and three terms of Theorem~\ref{finitepartlaw}.}\label{tab:finite}
\begin{tabular}{rrrrr}\toprule
$d$ & Direct $V$ & Two terms & Three terms & Direct minus three terms\\\midrule
32 & $-1.161595$ & $-1.124912$ & $-1.155593$ & $-0.0060025$\\
64 & $-1.080677$ & $-1.062427$ & $-1.083733$ & $0.0030554$\\
128 & $-1.032517$ & $-1.017794$ & $-1.033448$ & $0.0009310$\\
256 & $-0.996353$ & $-0.984320$ & $-0.996305$ & $-0.0000488$\\
\bottomrule\end{tabular}
\end{table}
The residual $(V+0.75)\ell$ takes the values $-1.4265,-1.3752,-1.3708,-1.3661$, approaching its predicted limit $-\frac{3\ell_0}{2}=-1.29935\ldots$ slowly, as expected with a remainder of order $\ell^{-1}$. The shift $\ell(\sqrt{-\frac{4V}{3}}-1)$ fitted at $d=256$ is $0.84616$, whereas $\ell_0=0.86623\ldots$; the difference is consistent with the separate constant $\delta_0=0.19425\ldots$. Direct quadrature of the isolated core areas at $\rho=256$ agrees with Proposition~\ref{core} to within $1.5\cdot10^{-5}$. These checks concern prescribed gaps; they do not test the phase subsequences of Theorem~\ref{signsix}.
For the mixed data ${\vect{u}}=(1,0.4)^t$, ${\vect{v}}=(-0.3,0.8)^t$ and $(\xi_-,\xi_+)=(0.75,1.5)$, the absolute errors of the unnormalized polynomial at $d=16,32,64,128$ were $0.1201,0.0830,0.0635,0.0270$, and doubling the step changed the quadratures by less than $9\cdot10^{-5}$.
\section{Discussion}
The flat spectrum detects approaching degeneracies but does not see the oscillator phases. Comparing each mode with the linear response to its own recorded gap separates the direct quartic interaction from the acceleration of the diagonal field. At first order the two modes share the same overlap integral, and the splitting is resolved only by the difference of their signed areas.

Which data matter depends on the separation of the crossings. For nearby crossings the leading splitting depends on the signed spacing, the two slopes and the oscillator states at the zeros, whereas widely separated crossings sample both sides of each zero. The sign-change argument selects one phase at a time and needs no statistical independence; its time bound, however, depends on the entrance data and need not be uniform as the two actions approach each other. The force bound in the regular chart motivated this analysis by its loss of control at a closing gap, but it gives no continuation theorem across the singular stratum.

\subsection*{Scope and further questions}
Proposition~\ref{magrec} gives gauge-invariant access to the labelled determinants within the family. Extending it to arbitrary trajectories would require a rule for transporting the relevant mode spaces through a degeneracy. The homogeneous ansatz also excludes other polarizations and all nonzero Fourier labels, and for general solutions the transfer of energy to those modes may change the picture.

Both logarithms survive because the averaged increments on opposite sides of a crossing can point in different directions. For equal actions Theorem~\ref{nearby} expresses the response through data at the zeros, but predicting these data from fixed entrance phases as the coupling varies remains open. Finally, beyond the first turning point a mode can return to a small gap; a theory of multiple passages would have to control the intermediate phases and the diagonal field simultaneously.

\paragraph{Data and code availability.}
All simulations are dimensionless and deterministic, and no experimental data enter the calculations. The supplementary archive contains the simulation code, CSV tables and figure scripts. The script \texttt{certificate.py} checks the rational bounds in Appendix~\ref{cert}. The companion script \texttt{verify\_identities.py} checks selected algebraic steps and numerical values. Neither script verifies the analytic estimates in full. Additional figures (the single-mode gain band, maps of the action experiment and the equal-action phase grid) are provided as supplementary material.

\paragraph{Acknowledgements.} AI tools (ChatGPT and Claude) have been used for assisting with mathematical reasoning, text revision, designing numerical experiments and implementation of verification scripts. The author reviewed all results, proofs and computations, and takes full responsibility for the content of the paper.

\appendix
\refstepcounter{section}\label{cert}
\section*{Appendix~\thesection: Rational enclosures and the infinite tail}
This appendix gives the details of the finite calculation behind Theorem~\ref{sharp}. The accompanying script \texttt{certificate.py} uses integer polynomial arithmetic and rational comparisons only; floating point is used just to display values, and the calculation is independent of the ODE simulations.

\paragraph{Finite sums.}
For $r=0,1$ let $p_r(s)=\sum\limits_{k=0}^{64}c_{r,k}s^{4k+r}$ with $c_{r,0}=1$ and
\[
 c_{r,k}=-\frac{c_{r,k-1}}{(4k+r)(4k+r-1)} .
\]
The infinite series solve the Weber equation with the data of $e$ and $o$, respectively. On $[0,8]$ the first omitted monomial and its derivative are each smaller than $5\cdot10^{-21}$ in absolute value, and by the recurrence the subsequent ratios are below $\frac{1}{10}$, so both uniform errors are below $10^{-20}$. Products are computed by convolving coefficient lists and a monomial $s^j$ is integrated by replacing it with $\frac{s^{j+1}}{j+1}$; the script works in the equivalent variable $\frac{s}{8}$.

Let $J(s)=\int\limits_0^s e(t)^4\,\dif t$ and $\mathcal A(X,Y)=4\int\limits_0^8 eoXY\,\dif s$. The finite sums are obtained by replacing $e,o$ with $p_0,p_1$ everywhere, including inside the primitives. Together with the parity formulas of Theorem~\ref{sharp} they give the bounds for the exact quantities in Table~\ref{tab:enclosures}.
\begin{table}[htbp]\centering
\caption{Rational enclosures at the cutoff $S=8$, from \texttt{certificate.py} and the truncation estimate below.}\label{tab:enclosures}
\begin{tabular}{lll}
\toprule
Quantity & Expression & Enclosure or upper bound\\
\midrule
$H(8)$ & $\int\limits_0^8 e^2o^2\,\dif s$ & $<0.91$\\
$J(8)$ & $\int\limits_0^8 e^4\,\dif s$ & $<1.33$\\
$\mathsf T_{22}$ & $-\mathcal A(e^2,H)$ & $<-1.21$\\
$\mathsf T_{33}$ & $\mathcal A(o^2,H)$ & $>2.50$\\
$\mathsf T_{11}$ & $\mathcal A(e^2,J)$ & $(3.04,3.07)$\\
$2\mathsf T_{13}$ & $\mathcal A(e^2,H)+\mathcal A(o^2,J)$ & $(6.13,6.15)$ \\
$L_*$ & $\mathsf T_{11}-3\mathsf T_{22}-2\mathsf T_{13}$ & $(0.543,0.545)$\\
\bottomrule
\end{tabular}
\end{table}

To control the truncation error we need a priori bounds. On $[0,1]$ the alternating series bound each solution by one in absolute value, and the differentiated series give the same bound for the derivatives at one. For either solution $y$ and $s>0$, $\left(y^2+\left(\frac{y'}{s}\right)^2\right)'=-\frac{2(y')^2}{s^3}$, so $e$, $o$ and both truncations are bounded by two on $[0,8]$. A product of eight factors therefore changes by at most $8\cdot2^7\cdot10^{-20}$, and even after integration over a triangle of area $32$, multiplication by four and linear combination, the error is below $10^{-12}$. The rational tests for $L_*$ use narrower endpoints than those in Table~\ref{tab:enclosures}.

\paragraph{Control beyond the cutoff.}
Beyond $s=8$ we use an energy argument. Write $x=\frac{s^2}{2}$ and $u(x)=\sqrt{s}\,y(s)$; then
\[
 u_{xx}+\left(1+\frac{3}{16x^2}\right)u=0,\qquad
 \frac{\dif}{\dif x}\left[u_x^2+\left(1+\frac{3}{16x^2}\right)u^2\right]
   =-\frac{3u^2}{8x^3}
\]
so the energy decreases. In terms of $s$ it reads
\[
 s\left(1+\frac{3}{4s^4}\right)y^2+s^{-1}\left(y'+\frac{y}{2s}\right)^2
\]
and at $s=8$ the polynomial bounds, including the errors of the derivatives, give the upper bounds $1$ for $e$ and $2.1$ for $o$. Consequently, for $s\ge8$, $s e^2\le1$, $s o^2\le2.1$, $s|eo|\le1.45$ and $H(s)\le0.91+\frac{2.1}{8}$.

Since the integrand of $B_S$ changes sign, we need a one-sided estimate. Let $u=\sqrt s\,e(s)$ and $v=\sqrt s\,o(s)$, differentiate in $x=\frac{s^2}{2}$, and put $K=uv+u_xv_x$. Then
\[
 K'=-\frac{3}{16x^2}(uv_x+u_xv),\qquad K(\infty)=1 
\]
where the limit $\alpha_0\beta_0\cos\left(\frac{\pi}{4}\right)=1$ follows from the differentiated Bessel formulas of Section~\ref{triple} and the reflection formula for the gamma function. The two energy bounds give $|uv_x+u_xv|\le\sqrt{2.1}<1.45$, hence $K\ge1-\frac{3(1.45)}{16\cdot32}>0.99$. Only points where $uv<0$ can increase $B_S$. There put $z=-uv$; then $u_xv_x=K+z$, and the energy bounds give
\[
 u^2+v^2\le3.1-u_x^2-v_x^2\le3.1-2(K+z)\le1.12-2z.
\]
Thus $z(u^2+v^2)\le z(1.12-2z)\le\frac{1.12^2}{8}=0.1568$. Returning to $s$, the positive part of the integrand of $B_S$ is at most $\frac{4(0.1568)H(s)}{s^2}$, and therefore, for every $S\ge8$ including $S=\infty$,
\[
 B_S-B_8\le\frac{4(0.1568)}8\left(0.91+\frac{2.1}{8}\right)<0.092 .
\]


\small\begin{thebibliography}{99}
\bibitem{sikora} A. S. Sikora, \emph{Character varieties of abelian groups}, Math. Z. 277 (2014), 241--256. \arx{1207.5284}.
\bibitem{lin} Y. Lin, S. Wan and H. Zhang, \emph{Connection Laplacian on discrete tori with converging property}, J. Funct. Anal. 289 (2025), 110984. \arx{2403.06105}.
\bibitem{mst} S. G. Matinyan, G. K. Savvidy and N. G. Ter-Arutyunyan-Savvidy, \emph{Classical Yang--Mills mechanics. Nonlinear color oscillations}, Zh. Eksp. Teor. Fiz. 80 (1981), 830--838; English transl. Sov. Phys. JETP 53 (1981), 421--425.
\bibitem{mm} S. G. Matinyan and B. M\"uller, \emph{Adventures of the coupled Yang--Mills oscillators I. Semiclassical expansion}, J. Phys. A 39 (2006), 45--60. \arx{quant-ph/0506214}.
\bibitem{pavel} H.-P. Pavel, \emph{Unconstrained Hamiltonian formulation of low energy $SU(3)$ Yang--Mills quantum theory}, \arx{1205.2237}.
\bibitem{kls} L. Kofman, A. Linde and A. A. Starobinsky, \emph{Towards the theory of reheating after inflation}, Phys. Rev. D 56 (1997), 3258. \arx{hep-ph/9704452}.
\bibitem{trap} L. Kofman, A. Linde, X. Liu, A. Maloney, L. McAllister and E. Silverstein, \emph{Beauty is attractive: moduli trapping at enhanced symmetry points}, JHEP 05 (2004), 030. \arx{hep-th/0403001}.
\bibitem{dod} V. V. Dodonov and A. V. Dodonov, \emph{Adiabatic amplification of the harmonic oscillator energy when the frequency passes through zero}, Entropy 25 (2023), 2. \arx{2303.08299}.
\bibitem{zener} C. Zener, \emph{Non-adiabatic crossing of energy levels}, Proc. R. Soc. Lond. A 137 (1932), 696--702. \doi{10.1098/rspa.1932.0165}.
\bibitem{rubin} H. Rubin and P. Ungar, \emph{Motion under a strong constraining force}, Comm. Pure Appl. Math. 10 (1957), 65--87. \doi{10.1002/cpa.3160100103}.
\bibitem{takens} F. Takens, \emph{Motion under the influence of a strong constraining force}, in: Global Theory of Dynamical Systems, Lecture Notes in Math. 819, Springer, Berlin, 1980, 425--445. \doi{10.1007/BFb0087006}.
\bibitem{bornemann} F. A. Bornemann and C. Sch\"utte, \emph{Homogenization of Hamiltonian systems with a strong constraining potential}, Physica D 102 (1997), 57--77. \doi{10.1016/S0167-2789(96)00245-X}.
\bibitem{manton} N. S. Manton, \emph{A remark on the scattering of BPS monopoles}, Phys. Lett. B 110 (1982), 54--56. \doi{10.1016/0370-2693(82)90950-9}.
\bibitem{janner} R. Janner, \emph{Perturbed geodesics on the moduli space of flat connections and Yang--Mills theory}, Math. Z. 273 (2013), 653--710. \doi{10.1007/s00209-012-1025-9}. See also \arx{1006.5340}.
\bibitem{popov} O. Lechtenfeld and A. D. Popov, \emph{Yang--Mills moduli space in the adiabatic limit}, J. Phys. A 48 (2015), 425401. \arx{1505.05448}.
\bibitem{seraj} A. Seraj and D. Van den Bleeken, \emph{Strolling along gauge theory vacua}, JHEP 08 (2017), 127. \arx{1707.00006}.
\bibitem{magnus} S. Blanes, F. Casas, J. A. Oteo and J. Ros, \emph{The Magnus expansion and some of its applications}, Phys. Rep. 470 (2009), 151--238. \arx{0810.5488}.
\bibitem{procesi} C. Procesi, \emph{The invariant theory of $n\times n$ matrices}, Adv. Math. 19 (1976), 306--381. \doi{10.1016/0001-8708(76)90027-X}.
\bibitem{dlmf} F. W. J. Olver, A. B. Olde Daalhuis, D. W. Lozier, B. I. Schneider, R. F. Boisvert, C. W. Clark, B. R. Miller, B. V. Saunders, H. S. Cohl and M. A. McClain (eds.), \emph{NIST Digital Library of Mathematical Functions}, \url{https://dlmf.nist.gov/}, Sections \href{https://dlmf.nist.gov/2.7}{2.7}, \href{https://dlmf.nist.gov/10.17}{10.17}, \href{https://dlmf.nist.gov/12.2.E19}{12.2.19}, \href{https://dlmf.nist.gov/12.9}{12.9}, \href{https://dlmf.nist.gov/13.4}{13.4}, \href{https://dlmf.nist.gov/13.7}{13.7}.

\end{thebibliography}
\end{document}